\documentclass[preprint,12pt]{elsarticle}

\usepackage{amssymb}
\usepackage{amsmath}

\usepackage{bm}
\usepackage{amsfonts}
\usepackage{algorithm}
\usepackage{booktabs}
\usepackage{multirow,diagbox}
\usepackage[caption=false,font=normalsize,labelfont=sf,textfont=sf]{subfig}
\usepackage{algpseudocode}
\usepackage{float}
\usepackage{adjustbox}
\usepackage{graphicx} 
\usepackage[hidelinks]{hyperref}
\begin{document}

\begin{frontmatter}



\title{An Adaptive Neural Network Using Radial Fundamental Solutions for Molecular Poisson-Boltzmann Interface Problems}

\author[1]{Bobo Lian}
\author[2,3]{Sheng Gui}
\author[2,3]{Benzhuo Lu\corref{mycorrespondingauthor}}
\ead{bzlu@lsec.cc.ac.cn}
\author[1]{Minxin Chen\corref{mycorrespondingauthor}}
\cortext[mycorrespondingauthor]{Corresponding author}
\ead{chenminxin@suda.edu.cn}
\affiliation[1]{organization={the School of Mathematical Sciences},
            addressline={Soochow University}, 
            city={Suzhou},
            postcode={215006}, 
            state={Jiangsu Province},
            country={China}}
\affiliation[2]{organization={SKLMS, NCMIS, Academy of Mathematics and Systems Science},
            addressline={Chinese Academy of Sciences},
            city={Beijing},
            postcode={100190},
            country={China}}
\affiliation[3]{organization={School of Mathematical Sciences},
            addressline={University of Chinese Academy of Sciences},
            city={Beijing},
            postcode={100049},
            country={China}}

\begin{abstract}
In this paper, an adaptive neural network based on the method of fundamental solutions (AMFSNet) is proposed for solving three-dimensional linearized and nonlinear Poisson-Boltzmann (PB) interface problems.
Specifically, a dual-branch radial basis function network is constructed, in which Laplace and Yukawa fundamental solutions serve as activation functions to represent the solute reaction potential and the homogeneous component of the solvent potential, respectively. 
To account for the nonlinear ionic response, particular solution basis functions are constructed by convolving Gaussian source functions with the Yukawa kernel, enabling analytical evaluation of the nonlinear PB residual.
To balance approximation accuracy and network compactness, a residual-driven adaptive basis enrichment strategy is introduced in conjunction with sparse regularization.
Furthermore, a multistage optimization strategy is developed to improve the stability of nonlinear optimization. Starting from the linearized PB solution, damped Picard iteration is combined with an adaptive charge continuation scheme to progressively incorporate the nonlinear ionic response.
At full charge, additional fundamental and particular solution basis functions are adaptively introduced according to the interface and solvent equation residuals. All network parameters are then jointly optimized using a block Levenberg-Marquardt algorithm.
Numerical experiments on spherical and molecular test cases demonstrate that, compared with existing neural network methods, AMFSNet achieves smaller interface potential jumps and more accurate electrostatic potential distributions and polar solvation free energies, while requiring substantially fewer parameters and less computational time on average.
The corresponding executable program is publicly available at \url{https://github.com/lianbobo/AMFSNet.git}.
\end{abstract}

\begin{graphicalabstract}
\includegraphics[width=\textwidth]{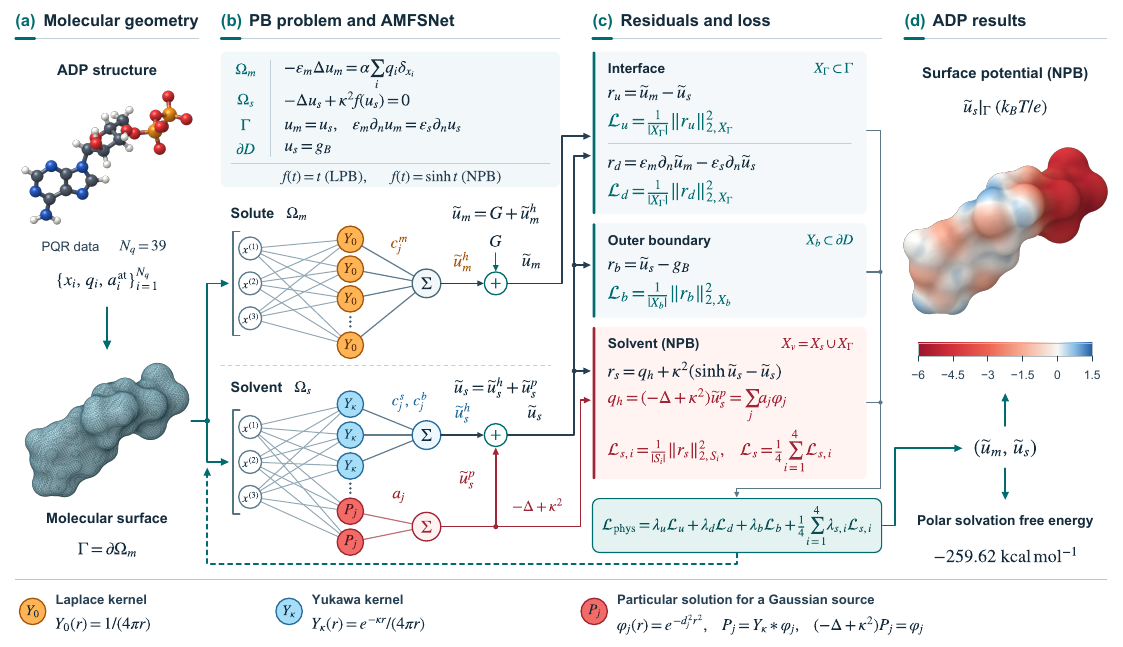}
\end{graphicalabstract}

\begin{highlights}
\item AMFSNet combines fundamental and particular solutions in a dual-branch RBF network.
\item Gaussian-Yukawa convolutions give an explicit formula for the nonlinear PB residual.
\item Residuals guide basis enrichment and joint refinement of centers and coefficients.
\item Charge continuation with damped Picard iteration precedes blockwise LM refinement.
\item Polar solvation energies differ from APBS by less than 0.31\% in all 10 NPB tests.
\end{highlights}

\begin{keyword}
Poisson-Boltzmann equation, molecular electrostatics, fundamental solutions, radial basis function networks, adaptive basis enrichment.
\end{keyword}

\end{frontmatter}



\section{Introduction}
\label{sec:introduction}

The Poisson-Boltzmann (PB) equation is widely used in biomolecular electrostatics to compute the electrostatic potential on both sides of a molecular interface~\cite{baker2001electrostatics,jurrus2018apbs}.
The surface potential helps quantify electrostatic complementarity at protein-protein interfaces~\cite{grassmann2023complementarity}, while the reaction potential at atomic charge sites enters the calculation of polar solvation free energies~\cite{lu2008review,zhao2024nonlinearenergy}.

Computing these potentials requires resolving both the singular fields of atomic point charges and the abrupt change in permittivity across an irregular molecular surface~\cite{geng2007singularities}.
For a symmetric monovalent electrolyte, the ionic response in the nonlinear PB (NPB) equation is proportional to $\sinh u_s$, where $u_s$ is the dimensionless solvent potential.
For $|u_s|\ll 1$, replacing $\sinh u_s$ by $u_s$ yields the linearized PB (LPB) equation.
This approximation can lose accuracy at high charge densities or low ionic strengths~\cite{fogolari1999linearized}.

Analytical solutions of the LPB equation are available for spherical models~\cite{kirkwood1934zwitterions}, but realistic molecular surfaces generally require numerical treatment.
Finite difference solvers such as the Adaptive Poisson-Boltzmann Solver (APBS)~\cite{jurrus2018apbs} discretize both subdomains on a Cartesian grid.
The matched interface and boundary method incorporates the interface conditions into the finite difference stencils~\cite{chen2011mibpb}, while unfitted finite elements accommodate curved interfaces on a background mesh~\cite{liu2024unfitted}.
For LPB problems, boundary element methods restrict the unknowns to the molecular surface~\cite{juffer1991macromolecule}, as in the adaptive fast multipole Poisson-Boltzmann solver (AFMPB)~\cite{lu2010afmpb}.
Extending this reduction to NPB problems is difficult because the nonlinear response acts as a volume source that depends on the unknown solvent potential~\cite{boschitsch2004hybrid,zhou2023kernelfree}.

A neural representation of the potential allows this source to be evaluated at arbitrary solvent points.
Variational methods train the network by minimizing an energy functional~\cite{liu2020mscalednn,huang2026neuralpb}, whereas strong-form physics-informed neural networks (PINNs) minimize equation and boundary residuals~\cite{raissi2019physics}.
Both approaches must accommodate the jump in the normal derivative across the dielectric interface.
A single network can encode the subdomain in an additional input~\cite{hu2022dcsnn,park2025nonlinearpinn} or incorporate cusp features~\cite{tseng2023cusp}.

An alternative is to represent the two fields separately and couple them through continuity of the potential and normal dielectric flux.
The interfaced neural network (INN) of Wu and Lu~\cite{wu2022inn} uses a residual network in each subdomain.
In XPPBE, Achondo et al.~\cite{achondo2025xppbe} use two multilayer perceptrons, one for the solute reaction potential and one for the solvent potential.
The interfaced operator network (IONet)~\cite{wu2024ionet} extends this idea to parametric problems using feedforward branch networks to encode input data and separate trunk networks for the subdomains.
The physics-informed PB models in these studies use hyperbolic tangent activations, with trainable slopes in the enhanced XPPBE model.
These activations allow smooth approximations within each subdomain but do not enforce the governing equations.
Even for LPB problems, training thus requires evaluating second derivatives in both subdomains and balancing the equation residuals against the interface and boundary residuals.

We eliminate both volume residuals from LPB training by choosing activation functions that satisfy the respective subdomain equations.
After analytical separation of the Coulomb singularities~\cite{chen2007finiteelement,geng2007singularities}, the solute reaction potential is harmonic and the solvent potential satisfies the homogeneous modified Helmholtz equation.
The method of fundamental solutions (MFS) approximates each field by a linear combination of fundamental solutions centered outside its subdomain~\cite{fairweather1998elliptic}.
For a transmission problem in conducting media, Ala et al.~\cite{ala2015coupled} placed sources on auxiliary surfaces and solved a coupled linear system for the coefficients of Laplace kernels in all regions.
For molecular LPB problems, we use the Laplace kernel $1/(4\pi r)$ in the solute and the Yukawa kernel $e^{-\kappa r}/(4\pi r)$ in the solvent.
Here, $r$ is the distance to the source and $\kappa$ is the screening parameter.

Source placement strongly affects both approximation accuracy and the conditioning of the collocation matrix~\cite{barnett2008stability}.
For the Laplace equation, Shigeta et al.~\cite{shigeta2012adaptive} selected sources from multiple layers by a weighted greedy QR decomposition, while Oh et al.~\cite{oh2019adaptive} used boundary residuals to add and remove sources.
Once the centers are fixed, the coefficients can be fitted by linear least squares.
Allowing the centers to move~\cite{mathon1977approximate,fairweather1998elliptic} makes the joint optimization nonlinear and generally nonconvex, even for the LPB equation.
Wang et al.~\cite{wang2025adaptivemfs} trained a PINN to predict source radii from prescribed angles while optimizing the MFS coefficients.
For molecular interfaces, a small potential jump can coexist with a large flux mismatch.
We therefore use both residuals to decide where to add Laplace and Yukawa sources.

For NPB problems, adding more Yukawa sources outside the solvent cannot account for the nonlinear ionic response.
Every such expansion satisfies the homogeneous modified Helmholtz equation, whereas the solvent potential satisfies $(-\Delta+\kappa^2)u_s=-\kappa^2(\sinh u_s-u_s)$.
A particular solution can account for the right-hand side.
For two-dimensional NPB problems with Dirichlet data, Wang et al.~\cite{wang2012trefftz} combined Picard iteration and radial basis function (RBF) interpolation with a hybrid Trefftz finite element method.
In molecular systems, changing the particular solution also changes the potential and dielectric flux at the interface.
Adjusting the homogeneous fields to restore continuity in turn modifies the solvent potential and hence the volume source.

To resolve this coupling while controlling the number of basis functions, we propose AMFSNet, a dual-branch RBF network based on the MFS for three-dimensional PB interface problems.
The main contributions are as follows.
\begin{itemize}
    \item Laplace and Yukawa fundamental solutions serve as activation functions in the solute and solvent branches, respectively. Both LPB equations hold identically, so training requires collocation only on the molecular interface and the outer boundary.
    \item Laplace-Yukawa pairs are adaptively added near local maxima of the weighted interface residual. The coordinates of individual sources are jointly optimized with their corresponding coefficients under geometric constraints. Sparse regularization is employed to identify and remove redundant basis functions.
    \item Convolving Gaussian sources with the Yukawa kernel yields particular solution basis functions. A common set of coefficients represents the particular solution and its volume source, enabling analytical evaluation of the NPB residual.
    \item For NPB problems, we start from the LPB solution and combine adaptive charge continuation with damped Picard iteration to obtain an initial approximation at full charge. Interface and solvent residuals then guide further basis enrichment. After each enrichment step, a block Levenberg-Marquardt (LM) method jointly optimizes all network parameters.
\end{itemize}

The remainder of this paper is organized as follows.
Section~\ref{sec:mathematical-formulation} presents the governing equations and solution representations.
Section~\ref{sec:methods} describes the network architecture and optimization algorithms.
Sections~\ref{sec:numerical-experiments} and~\ref{sec:conclusions} present the numerical results and conclusions, respectively.

\section{PB equations and solution representations}
\label{sec:mathematical-formulation}

\subsection{PB interface problems}
\label{subsec:pb-interface}

Let $D\subset\mathbb R^3$ be a bounded computational domain. The solute occupies $\Omega_m$ with $\overline{\Omega_m}\subset D$, and the solvent occupies $\Omega_s=D\setminus\overline{\Omega_m}$. The unit normal $\boldsymbol n$ on $\Gamma=\partial\Omega_m$ points into the solvent, and $\partial_n=\boldsymbol n\cdot\nabla$ on both sides. Let $u_m$ and $u_s$ denote the total electrostatic potentials in the solute and solvent, respectively, in units of $k_BT/e$. For a symmetric $1{:}1$ electrolyte with no free charge on $\Gamma$, the LPB and NPB problems share the following formulation~\cite{liu2024unfitted,achondo2025xppbe}.
\begin{subequations}
\label{eq:pb-linear-system}\label{eq:pb-nonlinear-system}
\begin{align}
 -\epsilon_m\Delta u_m
   &=\alpha\sum_{i=1}^{N_q}q_i\delta_{x_i}
       &&\text{in }\Omega_m, \label{eq:pb-nonlinear-molecule}\\
 -\Delta u_s+\kappa^2 f(u_s)&=0
       &&\text{in }\Omega_s, \label{eq:pb-nonlinear-solvent}\\
 u_m&=u_s &&\text{on }\Gamma, \label{eq:pb-total-potential-trace}\\
 \epsilon_m\partial_n u_m&=\epsilon_s\partial_n u_s
       &&\text{on }\Gamma, \label{eq:pb-total-flux-trace}\\
 u_s&=g_B &&\text{on }\partial D. \label{eq:pb-outer-dirichlet}
\end{align}
\end{subequations}
Here $f(t)=t$ for LPB and $f(t)=\sinh t$ for NPB. The relative permittivities $\epsilon_m$ and $\epsilon_s$ are constant in their respective regions. Each of the $N_q$ atomic sites $x_i\in\Omega_m$ has charge $e q_i$ and radius $a_i^{\mathrm{at}}$. The Dirac distribution at $x_i$ is denoted by $\delta_{x_i}$. With lengths in angstroms ($\ell_{\mathrm A}=10^{-10}\,\mathrm m$), the electrostatic scaling factor and inverse Debye length are
\begin{equation}
 \alpha=\frac{e^2}{\epsilon_0 k_BT\ell_{\mathrm A}},
 \qquad
 \kappa=\ell_{\mathrm A}\sqrt{\frac{2e^2 n_\infty}
                    {\epsilon_0\epsilon_s k_BT}},
 \qquad n_\infty=10^3N_Ac_\infty ,
 \label{eq:pb-debye-parameter}
\end{equation}
where $e$ is the elementary charge, $\epsilon_0$ the vacuum permittivity, $k_B$ the Boltzmann constant, and $T$ the absolute temperature. The number density $n_\infty$ of each ionic species is obtained from its bulk concentration $c_\infty$ in $\mathrm{mol\,L^{-1}}$ and the Avogadro constant $N_A$. The multiple Debye-H\"uckel (MDH) approximation~\cite{kweyu2020fast} gives the outer boundary potential
\begin{equation}
 g_B(x)=\frac{\alpha}{4\pi\epsilon_s}
 \sum_{i=1}^{N_q}q_i b_i\frac{e^{-\kappa r_i}}{r_i},
 \qquad b_i=\frac{e^{\kappa a_i^{\mathrm{at}}}}{1+\kappa a_i^{\mathrm{at}}},
 \quad r_i=\|x-x_i\|_2 .
 \label{eq:pb-mdh-data}
\end{equation}

Two- and three-component decompositions have been used to isolate the Coulomb singularities~\cite{lee2021regularization}. Here we adopt a two-component regularization that separates the
Coulomb potential $G$ only in the solute and retains the total potential in the solvent~\cite{achondo2025xppbe,geng2017twocomponent}.
\begin{equation}
 u_m=G+u_m^h,\qquad
 G(x)=\frac{\alpha}{4\pi\epsilon_m}\sum_{i=1}^{N_q}\frac{q_i}{r_i}.
 \label{eq:pb-coulomb-decomposition}
\end{equation}
Since $G$ accounts for all point charges, the reaction potential $u_m^h$ is harmonic. The solute equation and interface conditions become
\begin{subequations}
\label{eq:pb-regularized-jumps}
\begin{align}
 -\Delta u_m^h&=0 &&\text{in }\Omega_m, \label{eq:pb-reaction-laplace}\\
 u_m^h-u_s&=-G &&\text{on }\Gamma, \label{eq:pb-regularized-potential-jump}\\
 \epsilon_m\partial_n u_m^h-\epsilon_s\partial_n u_s
   &=-\epsilon_m\partial_nG &&\text{on }\Gamma. \label{eq:pb-regularized-flux-jump}
\end{align}
\end{subequations}
The solvent equation~\eqref{eq:pb-nonlinear-solvent} and outer boundary condition~\eqref{eq:pb-outer-dirichlet} remain unchanged.

\subsection{Fundamental solutions for the LPB equation}
\label{subsec:pb-fundamental-solutions}

For a center $z$, let $r=\|x-z\|_2$. The Laplace and Yukawa kernels are obtained by setting $\lambda=0$ and $\lambda=\kappa$, respectively, in the fundamental solution of $L_\lambda=-\Delta+\lambda^2$,
\begin{equation}
 Y_\lambda(r)=\frac{e^{-\lambda r}}{4\pi r},\qquad r>0,\quad\lambda\geq0.
 \label{eq:methods-radial}
\end{equation}
Away from the center, $L_\lambda Y_\lambda=0$. The normalization and the resulting distributional identity on $\mathbb R^3$ are
\begin{equation}
 \lim_{r\to0^+}\bigl[-4\pi r^2Y_\lambda'(r)\bigr]=1,\qquad
 L_\lambda Y_\lambda(\|x-z\|_2)=\delta_{x,z},
 \label{eq:pb-fundamental-identity}
\end{equation}
where $\delta_{x,z}:=\delta(x-z)$ denotes the Dirac distribution in $x$ centered at $z$.
For a differentiable radial basis function $F(r)$ with $r>0$, the normal derivative at $x\in\Gamma$ is given by
\begin{equation}
 \partial_n F(r)=F'(r)\frac{(x-z)\cdot\boldsymbol n(x)}{r},
 \qquad Y_\lambda'(r)=-\left(\lambda+\frac1r\right)Y_\lambda(r).
 \label{eq:mfs-normal-kernel}
\end{equation}

The method of fundamental solutions places each source outside its approximation domain~\cite{fairweather1998elliptic}. The Laplace, interior Yukawa, and auxiliary Yukawa source sets are
\begin{equation}
 \begin{aligned}
 Z^m&=\{z_j^m\}_{j=1}^{N_m}\subset\Omega_s,\qquad
 Z^s=\{z_j^s\}_{j=1}^{N_s}\subset\Omega_m,\\
 Z^b&=\{z_j^b\}_{j=1}^{N_b}\subset\mathbb R^3\setminus\overline D .
 \end{aligned}
 \label{eq:pb-source-sets}
\end{equation}
The auxiliary sources help fit $g_B$ on $\partial D$. Let $r_j^\ell=\|x-z_j^\ell\|_2$ for $\ell\in\{m,s,b\}$. The outputs of the solute and solvent branches are then given by
\begin{align}
 \widetilde u_m&=G+\widetilde u_m^h,\qquad
 \widetilde u_m^h=\sum_{j=1}^{N_m}c_j^mY_0(r_j^m),
 \label{eq:mfs-reaction-expansion}\\
 \widetilde u_s^h&=\sum_{j=1}^{N_s}c_j^sY_\kappa(r_j^s)
             +\sum_{j=1}^{N_b}c_j^bY_\kappa(r_j^b).
 \label{eq:mfs-solvent-expansion}
\end{align}
For LPB, $\widetilde u_s=\widetilde u_s^h$. Both subdomain equations hold for any coefficients, so only the interface and outer boundary conditions require fitting.

\subsection{Particular solutions for the NPB equation}
\label{subsec:pb-particular-solutions}

For NPB, the solvent equation can be written as
\begin{equation}
 L_\kappa u_s=-\mathcal N_\kappa(u_s),\qquad
 \mathcal N_\kappa(t)=\kappa^2(\sinh t-t).
 \label{eq:npb-screened-equation}
\end{equation}
The Yukawa expansion in \eqref{eq:mfs-solvent-expansion} satisfies $L_\kappa\widetilde u_s^h=0$ and thus cannot represent a nonzero volume source. To account for this source, we decompose the solvent potential into homogeneous and particular solutions~\cite{alves2005nonhomogeneous},
\begin{equation}
 u_s=u_s^h+u_s^p,\qquad L_\kappa u_s^h=0,\qquad
 L_\kappa u_s^p=-\mathcal N_\kappa(u_s).
 \label{eq:npb-split}
\end{equation}

The volume source is approximated using Gaussian radial basis functions with centers $Z^p=\{z_j^p\}_{j=1}^{N_p}\subset\mathbb R^3$ and shape parameters $d_j>0$,
\begin{equation}
 -\mathcal N_\kappa(u_s(x))\approx q_h(x)
 =\sum_{j=1}^{N_p}a_j\varphi_j(r_j^p),\qquad
 \varphi_j(r)=e^{-d_j^2r^2}.
 \label{eq:npb-source-approximation}
\end{equation}
For each Gaussian source, a particular solution is constructed by convolution with the Yukawa kernel. Both functions are radial, so the convolution depends only on $r=\|x-z_j^p\|_2$,
\begin{equation}
 P_j(r)=(Y_\kappa*\varphi_j)(x-z_j^p)
 =\int_{\mathbb R^3} Y_\kappa(\|x-y\|_2)
                   \varphi_j(\|y-z_j^p\|_2)\,dy .
 \label{eq:gauss-convolution}
\end{equation}
Applying $L_\kappa$ with respect to $x$ and using
\eqref{eq:pb-fundamental-identity} yields
\begin{equation}
 L_\kappa P_j(r)=\int_{\mathbb R^3}\delta_{x,y}\,
 \varphi_j(\|y-z_j^p\|_2)\,dy=\varphi_j(r).
 \label{eq:gauss-operator}
\end{equation}

For $r>0$, integration over the angular variables in spherical coordinates centered at $x$ yields
\begin{equation}
 P_j(r)=\frac{1}{4d_j^2r}
 \int_0^\infty e^{-\kappa\rho}
 \left[e^{-d_j^2(\rho-r)^2}
 -e^{-d_j^2(\rho+r)^2}\right]d\rho,
 \label{eq:gauss-angular}
\end{equation}
where $\rho=\|x-y\|_2$.
Completing the square gives the closed form
\begin{equation}
 \begin{aligned}
 P_j(r)&=\frac{\sqrt{\pi}}{8d_j^3r}
 \left[E_j^-(r)-E_j^+(r)\right],\\
 E_j^\pm(r)&=e^{\beta_j^2\pm\kappa r}
 \operatorname{erfc}(\beta_j\pm d_jr),
 \qquad \beta_j=\frac{\kappa}{2d_j}.
 \end{aligned}
 \label{eq:npb-particular-kernel}
\end{equation}
where $\operatorname{erfc}$ is the complementary error function. The singularity at $r=0$ is removable, as seen from the expansion
\begin{equation}
 \begin{aligned}
 P_j(0)&=\frac{1}{2d_j^2}
 -\frac{\sqrt{\pi}\kappa}{4d_j^3}e^{\chi_j^2}\operatorname{erfc}(\chi_j),\\
 P_j(r)&=P_j(0)+\frac{\kappa^2P_j(0)-1}{6}r^2+O(r^4).
 \end{aligned}
 \label{eq:npb-center-expansion}
\end{equation}
Thus $P_j'(0)=0$, and $z_j^p$ may lie on either side of $\Gamma$ or on $\Gamma$ itself. For $r>0$, the radial derivative in
\eqref{eq:mfs-normal-kernel} is
\begin{equation}
 P_j'(r)=\frac{1}{r}\left[
 \frac{\varphi_j(r)}{2d_j^2}
 -\frac{\sqrt{\pi}\kappa}{8d_j^3}\bigl(E_j^-(r)+E_j^+(r)\bigr)-P_j(r)
 \right].
 \label{eq:npb-particular-normal}
\end{equation}

By \eqref{eq:gauss-operator}, the particular solution and the volume source share the same coefficients $a_j$,
\begin{equation}
 \widetilde u_s=\widetilde u_s^h+\widetilde u_s^p,\qquad
 \widetilde u_s^p=\sum_{j=1}^{N_p}a_jP_j(r_j^p),\qquad
 L_\kappa\widetilde u_s^p=q_h .
 \label{eq:npb-particular-space}
\end{equation}
Since $L_\kappa\widetilde u_s^h=0$, the solvent residual can be evaluated analytically without numerical differentiation,
\begin{equation}
 r_s=-\Delta\widetilde u_s+\kappa^2\sinh\widetilde u_s
     =q_h+\kappa^2\bigl(\sinh\widetilde u_s-\widetilde u_s\bigr).
 \label{eq:npb-strong-residual}
\end{equation}
Substituting \eqref{eq:npb-split} into the interface and boundary conditions gives
\begin{equation}
 \begin{aligned}
 u_m^h-u_s^h&=-G+u_s^p &&\text{on }\Gamma,\\
 \epsilon_m\partial_n u_m^h-\epsilon_s\partial_n u_s^h
   &=-\epsilon_m\partial_nG+\epsilon_s\partial_n u_s^p &&\text{on }\Gamma,\\
 u_s^h&=g_B-u_s^p &&\text{on }\partial D .
 \end{aligned}
 \label{eq:npb-adjusted-traces}
\end{equation}
These conditions couple both homogeneous fields to the particular solution, motivating the joint optimization of the two branches.

\section{AMFSNet architecture and adaptive optimization}
\label{sec:methods}

\begin{figure}[!ht]
  \centering
  \includegraphics[width=\linewidth]{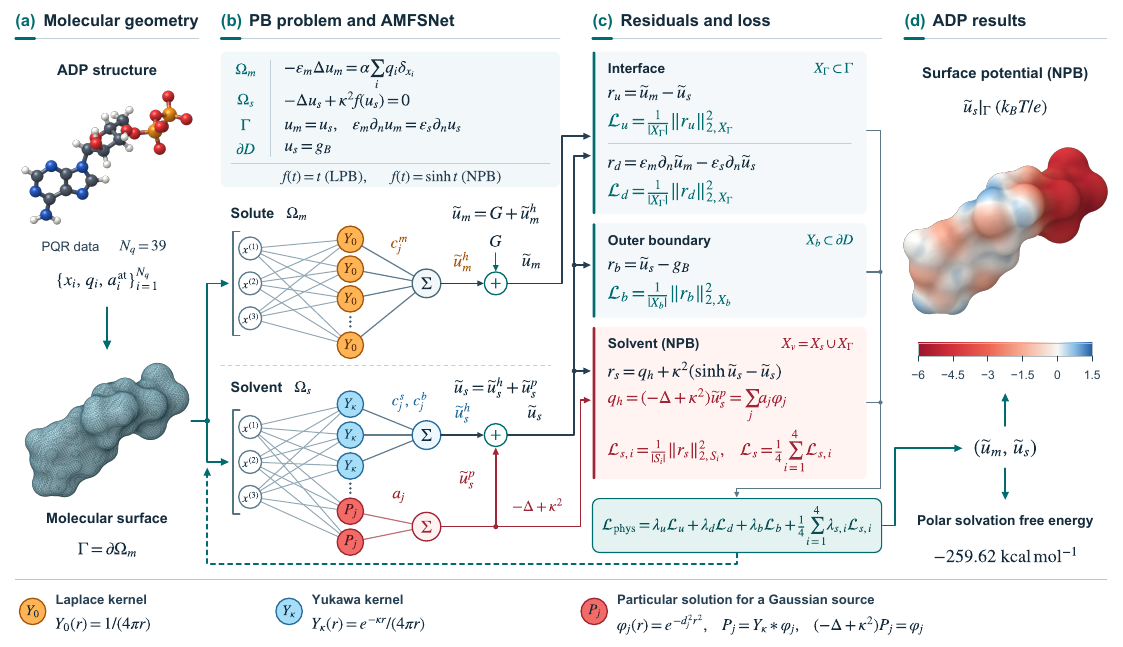}
  \caption{Overall framework of the proposed AMFSNet method. (a) Molecular surface generated from PQR data. (b) PB interface problem and network architecture. (c) Residuals and loss terms. (d) Surface potential and polar solvation free energy for the NPB problem.}
  \label{fig:AMFSNet}
\end{figure}

The fundamental and particular solutions in Section~\ref{sec:mathematical-formulation} serve as activation functions in the two branches of AMFSNet, which are coupled through the interface conditions (Fig.~\ref{fig:AMFSNet}).

\subsection{Dual-branch radial basis function network}
\label{subsec:mfs-representation}

Given $x\in\mathbb R^3$, the solute branch evaluates the Laplace kernels $Y_0$, while the solvent branch evaluates the Yukawa kernels $Y_\kappa$ and, for NPB problems, the particular solutions $P_j$. Each output layer forms a linear combination of the corresponding activations.

For $X=\{y_i\}$, let $r_{ij}^\ell=\|y_i-z_j^\ell\|_2$ for $\ell\in\{m,s,b,p\}$. The activation matrices and the Gaussian source matrix $Q$ are
\begin{equation}
 \begin{aligned}
 {}[H_m(X)]_{ij}&=Y_0(r_{ij}^m),&
 {}[H_\ell(X)]_{ij}&=Y_\kappa(r_{ij}^\ell),\quad \ell\in\{s,b\},\\
 {}[P(X)]_{ij}&=P_j(r_{ij}^p),&
 {}[Q(X)]_{ij}&=\varphi_j(r_{ij}^p).
 \end{aligned}
 \label{eq:mfs-basis-matrices}
\end{equation}
Let $\boldsymbol c^\ell=(c_j^\ell)_{j=1}^{N_\ell}$, $\ell\in\{m,s,b\}$, and $\boldsymbol a=(a_j)_{j=1}^{N_p}$ denote the coefficients of the fundamental and particular solutions, respectively.

The predicted potentials and the associated volume source on $X$ are
\begin{equation}
 \begin{aligned}
 \widetilde{\boldsymbol u}_{m,X}
   &=\boldsymbol G_X+\underbrace{H_m(X)\boldsymbol c^m}
                              _{\widetilde{\boldsymbol u}_{m,X}^h},\\
 \widetilde{\boldsymbol u}_{s,X}
   &=\underbrace{H_s(X)\boldsymbol c^s+H_b(X)\boldsymbol c^b}
                _{\widetilde{\boldsymbol u}_{s,X}^h}
     +\underbrace{P(X)\boldsymbol a}_{\widetilde{\boldsymbol u}_{s,X}^p},\\
 \boldsymbol q_{h,X}&=Q(X)\boldsymbol a .
 \end{aligned}
 \label{eq:amfs-network-outputs}
\end{equation}
By \eqref{eq:gauss-operator}, $\widetilde u_s^p$ and $q_h$ share the same coefficients $\boldsymbol a$.

With centers $\boldsymbol z^\ell=(z_j^\ell)_{j=1}^{N_\ell}$ and Gaussian shape parameters $\boldsymbol d=(d_j)_{j=1}^{N_p}$, the LPB and NPB parameter sets are
\begin{align}
 \Theta_L&=\big((\boldsymbol c^m,\boldsymbol z^m),
                (\boldsymbol c^s,\boldsymbol z^s),
                (\boldsymbol c^b,\boldsymbol z^b)\big),
 \label{eq:methods-linear-parameters}\\
 \Theta_N&=(\Theta_L,\boldsymbol a,\boldsymbol z^p,\boldsymbol d).
 \label{eq:methods-nonlinear-parameters}
\end{align}
Each basis function has three center coordinates and one coefficient, and each $P_j$ also has a shape parameter $d_j$. This gives \mbox{$M=4(N_m+N_s+N_b)+5N_p$} parameters in total, with $N_p=0$ for LPB.

\subsection{Loss function design}
\label{subsec:mfs-collocation}

Let $X_\Gamma\subset\Gamma$, $X_b\subset\partial D$, and $X_s\subset\Omega_s$ denote the training sets. For NPB problems, the solvent equation is enforced on $X_v=X_s\cup X_\Gamma$, with $r_s$ evaluated from the solvent side on $\Gamma$. The residuals in Fig.~\ref{fig:AMFSNet}(c) are
\begin{equation}
 \begin{aligned}
 r_u&=\widetilde u_m-\widetilde u_s &&\text{on }X_\Gamma,\\
 r_d&=\epsilon_m\partial_n\widetilde u_m
          -\epsilon_s\partial_n\widetilde u_s &&\text{on }X_\Gamma,\\
 r_b&=\widetilde u_s-g_B &&\text{on }X_b,\\
 r_s&=q_h+\kappa^2(\sinh\widetilde u_s-\widetilde u_s)
       &&\text{on }X_v\quad\text{(NPB only)}.
 \end{aligned}
 \label{eq:mfs-residuals}
\end{equation}
With $|X|$ denoting the number of points in $X$ and $\|r\|_{2,X}^2=\sum_{x\in X}|r(x)|^2$, the interface and boundary losses are
\begin{equation}
 \mathcal L_u=\frac{\|r_u\|_{2,X_\Gamma}^2}{|X_\Gamma|},\qquad
 \mathcal L_d=\frac{\|r_d\|_{2,X_\Gamma}^2}{|X_\Gamma|},\qquad
 \mathcal L_b=\frac{\|r_b\|_{2,X_b}^2}{|X_b|}.
 \label{eq:methods-components}
\end{equation}

To resolve the ionic response near $\Gamma$, $X_v$ is partitioned into four groups according to the signed distance $s_\Gamma$ to $\Gamma$, which is measured in angstroms and is positive in the solvent,
\begin{equation}
 \begin{aligned}
 S_1&=X_\Gamma,&
 S_2&=\{x\in X_s:s_\Gamma(x)\leq 1\},\\
 S_3&=\{x\in X_s:1<s_\Gamma(x)\leq 4\},&
 S_4&=\{x\in X_s:s_\Gamma(x)>4\}.
 \end{aligned}
 \label{eq:amfs-solvent-groups}
\end{equation}
The unweighted solvent loss is the average of the four group losses,
\begin{equation}
 \mathcal L_{s,i}=\frac{\|r_s\|_{2,S_i}^2}{|S_i|},\qquad
 \mathcal L_s=\frac14\sum_{i=1}^4\mathcal L_{s,i}.
 \label{eq:amfs-solvent-components}
\end{equation}
To account for variations in the magnitude of the ionic response, the four groups are weighted separately in the physical loss,
\begin{equation}
 \mathcal L_{\mathrm{phys}}(\Theta)
 =\lambda_u\mathcal L_u+\lambda_d\mathcal L_d+\lambda_b\mathcal L_b
  +\frac14\sum_{i=1}^4\lambda_{s,i}\mathcal L_{s,i}.
 \label{eq:npb-physical-loss}
\end{equation}
Here $\Theta=\Theta_N$ for NPB. For LPB, $\Theta=\Theta_L$ and the last term is omitted because both subdomain equations hold identically.

The first three weights are determined by the data in \eqref{eq:pb-regularized-jumps} and \eqref{eq:pb-outer-dirichlet}. They are computed on the initial sets $X_\Gamma^{(0)}$ and $X_b^{(0)}$ and held fixed during training,
\begin{equation}
 \lambda_u=\frac{1}{\|G\|_{2,X_\Gamma^{(0)}}^2},\qquad
 \lambda_d=\frac{1}{\|\epsilon_m\partial_nG\|_{2,X_\Gamma^{(0)}}^2},\qquad
 \lambda_b=\frac{1}{\|g_B\|_{2,X_b^{(0)}}^2}.
 \label{eq:amfs-full-weights}
\end{equation}
For $\kappa>0$, the solvent weights are initialized using the LPB prediction $\widetilde u_{s,L}$ on the same domain $D$,
\begin{equation}
 \lambda_{s,i}=
 \left[
 \kappa^4\left(1+\frac{\epsilon_s}{\epsilon_m}\frac{1}{|S_i|}
 \sum_{x\in S_i}\widetilde u_{s,L}(x)^2
 \left(1+\frac{\widetilde u_{s,L}(x)^2}{4}\right)\right)
 \right]^{-1}.
 \label{eq:npb-solvent-scales}
\end{equation}
For the least-squares problems below, let $\boldsymbol r_s$ denote the residual vector on $X_v$. The weighted solvent loss is expressed in terms of a diagonal matrix $W_s$ as
\begin{equation}
 \|W_s\boldsymbol r_s\|_2^2
 =\frac14\sum_{i=1}^4\lambda_{s,i}\mathcal L_{s,i},
 \qquad (W_s)_{xx}=\sqrt{\frac{\lambda_{s,i}}{4|S_i|}},\quad x\in S_i .
 \label{eq:npb-weighted-solvent-loss}
\end{equation}

In addition to \eqref{eq:pb-source-sets}, the Laplace and interior Yukawa centers must remain at least $d_{\min}>0$ from $\Gamma$,
\begin{equation}
 s_\Gamma(z_j^m)\geq d_{\min},\qquad
 s_\Gamma(z_j^s)\leq-d_{\min}.
 \label{eq:mfs-source-feasibility}
\end{equation}
Gaussian centers may lie on either side of $\Gamma$ or on $\Gamma$ itself. Let $\mathcal A$ denote the set of network parameters satisfying \eqref{eq:pb-source-sets}, \eqref{eq:mfs-source-feasibility}, and $d_j>0$ for $j=1,\ldots,N_p$.

\subsection{Adaptive optimization for the LPB equation}
\label{subsec:lpb-optimization}

Two layers of sources are used to initialize the LPB network. The first provides spatial coverage, and the second targets the residuals of the first fit. The centers and coefficients are then optimized jointly (Algorithm~\ref{alg:lpb-adaptive-training}).

\subsubsection{Two-layer source initialization}
\label{subsec:mfs-initialization}

Let $\mathcal V$ denote the surface mesh vertices and $r_q(x)$ the distance from $x$ to the nearest charged site. The two layers are generated using normal offsets $d_{\rm far}$ and $d_{\rm near}$, with
\begin{equation}
 d_{\rm far}=\min\left\{0.8\,\text{\AA},
   \operatorname{median}_{x\in\mathcal V}r_q(x)\right\},\qquad
 d_{\min}=0.1d_{\rm far}\leq d_{\rm near}<d_{\rm far}.
 \label{eq:mfs-background-depth}
\end{equation}
At each vertex $x\in\mathcal V$, the candidate Laplace and Yukawa centers for either offset $d\in\{d_{\rm far},d_{\rm near}\}$ are
\begin{equation}
 z^m(x,d)=x+d\boldsymbol n(x),\qquad
 z^s(x,d)=x-d\boldsymbol n(x).
 \label{eq:amfs-offset-pair}
\end{equation}
Only candidates satisfying \eqref{eq:pb-source-sets} and \eqref{eq:mfs-source-feasibility} are retained. Each layer contains at most $K_{\rm init}$ sources per branch.

\paragraph{First layer}
At $d=d_{\rm far}$, farthest-point sampling (FPS) is applied separately to each admissible candidate set $\mathcal C^\ell$, $\ell\in\{m,s\}$. The first center is selected at random. Given the set $Z_k^\ell$ of $k$ selected centers, the next center maximizes its distance to the nearest selected center,
\begin{equation}
 z_{k+1}^\ell\in
 \underset{z\in\mathcal C^\ell\setminus Z_k^\ell}{\arg\max}
 \ \min_{y\in Z_k^\ell}\|z-y\|_2 .
 \label{eq:mfs-fps}
\end{equation}
Sampling stops at $K_{\rm init}$ centers or when no candidates remain.

At fixed centers, the LPB residuals in \eqref{eq:mfs-residuals} form the vector $A\boldsymbol c-\boldsymbol b$. With
$\boldsymbol c=((\boldsymbol c^m)^\top,(\boldsymbol c^s)^\top, (\boldsymbol c^b)^\top)^\top$ and $H_{\ell,\Gamma}=H_\ell(X_\Gamma)$,
\begin{equation}
 A=\begin{bmatrix}
 H_{m,\Gamma}&-H_{s,\Gamma}&-H_{b,\Gamma}\\
 \epsilon_m\partial_n H_{m,\Gamma}&-\epsilon_s\partial_n H_{s,\Gamma}&
 -\epsilon_s\partial_n H_{b,\Gamma}\\
 0&H_s(X_b)&H_b(X_b)
 \end{bmatrix},\quad
 \boldsymbol b=\begin{bmatrix}
 -\boldsymbol G_\Gamma\\
 -\epsilon_m\partial_n\boldsymbol G_\Gamma\\
 \boldsymbol g_B
 \end{bmatrix}.
 \label{eq:mfs-weighted-system}
\end{equation}
The last column block is omitted if $N_b=0$. The coefficients are fitted by weighted linear least squares,
\begin{equation}
 \min_{\boldsymbol c}\|\boldsymbol R\|_2^2,\qquad
 \boldsymbol R=W_L(A\boldsymbol c-\boldsymbol b),
 \label{eq:mfs-initial-weights}
\end{equation}
where $W_L$ scales the rows for $r_u$, $r_d$ and $r_b$ by $\sqrt{\lambda_u/|X_\Gamma|}$, $\sqrt{\lambda_d/|X_\Gamma|}$ and $\sqrt{\lambda_b/|X_b|}$, respectively.

\paragraph{Second layer}
At $d=d_{\rm near}$, candidates are ranked by their correlation with the weighted residual $\boldsymbol R$ of the first fit. Let $\boldsymbol p_z$ denote the column that a candidate at $z$ would add to $W_L A$. With the existing coefficients fixed, fitting only the new coefficient $\xi$ reduces the loss by
\begin{equation}
 \Delta(z)=\|\boldsymbol R\|_2^2-
 \min_{\xi\in\mathbb R}\|\boldsymbol R+\xi\boldsymbol p_z\|_2^2
 =\frac{|\boldsymbol p_z^\top\boldsymbol R|^2}{\|\boldsymbol p_z\|_2^2},
 \qquad \boldsymbol p_z\ne\boldsymbol 0 .
 \label{eq:mfs-local-gain}
\end{equation}
This score is independent of the scaling of $\boldsymbol p_z$. In each branch, up to $K_{\rm init}$ candidates with the largest positive scores are retained. The two layers are merged, and \eqref{eq:mfs-initial-weights} is solved again on the same training points to refit all coefficients jointly.

\subsubsection{Adaptive basis selection and joint optimization}
\label{subsec:mfs-optimization}

The coefficients and centers of both layers are jointly optimized using Adam~\cite{kingma2014adam} with an $L_1$ penalty on each branch,
\begin{equation}
 \min_{\boldsymbol c,\,\boldsymbol z^m,\,\boldsymbol z^s}
 \ \mathcal L_{\mathrm{phys}}(\Theta_L)
 +\eta_m\|\boldsymbol c^m\|_1+\eta_s\|\boldsymbol c^s\|_1,
 \qquad \Theta_L\in\mathcal A .
 \label{eq:mfs-adam-loss}
\end{equation}
The penalty weights are fixed at $\eta_\ell=10^{-6}/\|\boldsymbol c_{\rm init}^\ell\|_1$, $\ell\in\{m,s\}$, using the coefficients from the two-layer fit. Any auxiliary Yukawa centers outside $D$ remain fixed. If a proposed
center violates the geometric constraints, its displacement is shortened by bisection until feasibility is restored.

\paragraph{Sampling}
At each epoch, one point is sampled uniformly at random within each surface triangle. For subsequent sampling and basis selection, the weighted interface residual at each point is evaluated as
\begin{equation}
 E_i=\sqrt{\lambda_u r_u(y_i)^2+\lambda_d r_d(y_i)^2},
 \qquad y_i\in X_\Gamma .
 \label{eq:mfs-add-residual}
\end{equation}
From the second epoch onward, triangles are ranked by the largest $E_i$ among their samples in the preceding epoch. Two additional points are sampled uniformly in each of the top $10\%$ of triangles. The outer boundary training set $X_b=X_b^{(0)}$ and the loss weights in \eqref{eq:amfs-full-weights} remain fixed throughout training.

\paragraph{Basis addition}
Let $J_1$ and $J_2$ denote the mean training losses over the first and second halves of the last $\tau_e$ recorded epochs, respectively. During the first $80\%$ of training, new sources are considered when
\begin{equation}
 |J_2-J_1|\leq\tau_{\rm add}\,J_1,
 \qquad \tau_e=60,\quad\tau_{\rm add}=0.06 .
 \label{eq:mfs-stall}
\end{equation}
To avoid clustering, non-maximum suppression (NMS) is applied to the current $E_i$ values. The point with the largest positive $E_i$ is selected as an anchor, and all points within $2h_\Gamma$ are excluded, where $h_\Gamma$ is the median surface edge length. This is repeated until $K_{\rm add}$ anchors have been selected or no eligible points
remain. Each anchor generates two candidates by \eqref{eq:amfs-offset-pair} with $d=d_{\rm near}$. The candidates are screened independently. If any sources are added, all coefficients are refitted by \eqref{eq:mfs-initial-weights}. The loss history is cleared after each attempt.

\paragraph{Basis removal}
Every 100 Adam updates, the centers are held fixed and the coefficients are refined by Lasso~\cite{tibshirani1996regression}. A basis function and its center are removed if $|c_j^\ell|<\tau_d$, where
$\tau_d=10^{-6}$ and $\ell\in\{m,s\}$.

After the last epoch, all retained coefficients are refitted at fixed centers by \eqref{eq:mfs-initial-weights} without the sparsity penalties to reduce shrinkage bias. For NPB problems, the LPB solution on the same domain $D$ provides the initial approximation for charge continuation.

\begin{algorithm}[!ht]
\caption{Adaptive solution of the LPB equation}
\label{alg:lpb-adaptive-training}
\small
\algrenewcommand\algorithmicrequire{\textbf{Input}}
\algrenewcommand\algorithmicensure{\textbf{Output}}
\begin{algorithmic}[1]
 \Require Surface mesh, PB data, $X_\Gamma^{(0)}$, $X_b^{(0)}$, $d_{\rm near}$, $K_{\rm init}$, $K_{\rm add}$, and $T_{\max}$.
 \Ensure Retained centers and fitted coefficients.
 \State Generate candidates by \eqref{eq:amfs-offset-pair} and enforce \eqref{eq:pb-source-sets} and \eqref{eq:mfs-source-feasibility}.
 \State Select the first layer by FPS and solve \eqref{eq:mfs-initial-weights}.
 \State Select the second layer by \eqref{eq:mfs-local-gain} and refit both layers jointly.
 \For{$k=1,\ldots,T_{\max}$}
   \State Resample $X_\Gamma$, using the previous epoch's $E_i$ values if $k>1$.
   \For{each interface mini-batch}
     \State Take a constrained Adam step for \eqref{eq:mfs-adam-loss} with $X_b=X_b^{(0)}$.
     \State Every 100 updates, apply Lasso and remove sources with $|c_j^\ell|<\tau_d$.
   \EndFor
   \State Record the mean training loss for epoch $k$.
   \If{$k\leq0.8T_{\max}$ and \eqref{eq:mfs-stall} holds over $\tau_e$ recorded epochs}
     \State Select anchors by NMS, add admissible sources, and refit if needed.
     \State Clear the loss history.
   \EndIf
 \EndFor
 \State Refit all retained coefficients by \eqref{eq:mfs-initial-weights} without sparsity penalties.
\end{algorithmic}
\end{algorithm}

\subsection{Adaptive optimization for the NPB equation}
\label{subsec:npb-optimization}

For each NPB problem, the LPB equation is first solved on the same domain $D$ by Algorithm~\ref{alg:lpb-adaptive-training} with all optimization parameters set as in Section~\ref{subsec:lpb-optimization}. The resulting LPB solution initializes both branches for the nonlinear stage (Algorithm~\ref{alg:methods}).

Once the LPB solution is obtained, the nonlinear training and validation sets are generated and held fixed throughout Picard iteration, basis enrichment, and joint optimization. Successive losses are thus evaluated
on the same points. Each triangle contributes its centroid and one point sampled uniformly at random to $X_\Gamma$. The set $X_b$ contains $10\,000$ points. 
For a mesh with $V=|\mathcal V|$ vertices, the number of bulk solvent training points is set to $N_{\rm bulk}=\min\{50\,000,\max\{20\,000,2V\}\}$. To increase the sampling density near the molecular interface, $70\%$ of the bulk solvent points are generated by displacing interface points along the outward normal, with offset distances sampled uniformly from $[0.03,6.0]$~\AA. The remaining $30\%$ are sampled uniformly within the cubic domain $D$. Only solvent points are retained in $X_s$. The independent validation set contains $10\,000$ random points on $\Gamma$, $20\,000$ in $\Omega_s$, and $3\,000$ on $\partial D$.

\subsubsection{Residual-based initialization of Gaussian sources}
\label{subsec:gauss-initialization}

Since $L_\kappa\widetilde u_{s,L}=0$, the LPB prediction leaves the NPB residual $\mathcal N_\kappa(\widetilde u_{s,L})$. Let $\tau\in(0,1]$ denote the charge fraction. Scaling each $q_i$ by $\tau$ and dividing both potentials by $\tau$ preserves the interface and boundary data. The normalized solvent residual $r_{s,\tau}$ and nonlinear
term $\mathcal N_{\kappa,\tau}$ are
\begin{equation}
 r_{s,\tau}=q_h+\mathcal N_{\kappa,\tau}(\widetilde u_s),\qquad
 \mathcal N_{\kappa,\tau}(t)=\kappa^2
 \left(\frac{\sinh(\tau t)}{\tau}-t\right).
 \label{eq:gauss-continuation}
\end{equation}
At full charge, $r_{s,1}=r_s$ in \eqref{eq:npb-strong-residual}. Initially $q_h=0$, so the target at the first charge level $\tau_1$ given by \eqref{eq:gauss-charge-level} is $-\mathcal N_{\kappa,\tau_1}(\widetilde u_{s,L})$.

\paragraph{Candidate centers}
For $y\in S_i$, the sampling weight is $e_s(y)=\sqrt{\lambda_{s,i}}\,|r_{s,\tau}(y)|$. Each solvent point is assigned to its nearest point in $X_\Gamma$. An interface point receives the largest $e_s$ among itself and its assigned points. Weighted farthest-point sampling (WFPS) uses these weights on $X_\Gamma$ and $e_s$ on $X_s$. In each set, the first point has maximum weight. Subsequent points maximize the weight times the squared distance
to the nearest selected point.

For selected points $x\in X_\Gamma$ and $y\in X_s$, the candidate centers and initial shape parameters are
\begin{equation}
 d_j^{(0)}=
 \begin{cases}
  \alpha_s(x)/2, & z_j^p=x,\\
  \sqrt{\alpha_s(x)/(2r_q(x))}, & z_j^p=x-r_q(x)\boldsymbol n(x),\\
  \sqrt{3(1+\kappa r_q(y))/2}\,/r_q(y), & z_j^p=y .
 \end{cases}
 \label{eq:gauss-shape-initial}
\end{equation}
The outward decay rate $\alpha_s=\max\{3\kappa,-\partial_n\log| \mathcal N_{\kappa,\tau}(\widetilde u_s)|\}$ defaults to $3\kappa$ where the source vanishes. This bound reflects the cubic leading term of $\sinh t-t$. The values $d_j^{(0)}$ are clipped to $[\kappa/\sqrt{2},2\sqrt{2}/h_\Gamma]$.

\paragraph{Basis selection}
Let $\mathcal J$ index the selected Gaussians and $Q_{\mathcal J}$ denote the corresponding columns of $Q(X_v)$. The vector $\boldsymbol\xi$ contains the trial coefficients of these sources. Starting from $\mathcal J=\varnothing$,
orthogonal least squares~\cite{chen1991orthogonal} adds the candidate that most reduces the fitting error
\begin{equation}
 \min_{\boldsymbol\xi\in\mathbb R^{|\mathcal J|}}
 \big\|W_s(Q_{\mathcal J}\boldsymbol\xi+\boldsymbol r_{s,\tau})\big\|_2^2,
 \label{eq:gauss-source-selection}
\end{equation}
where $\boldsymbol r_{s,\tau}$ is the residual vector on $X_v$. Selection stops when the error or its next reduction falls below tolerance. Only the centers and widths are retained. The trial vector $\boldsymbol\xi$ is discarded and $\boldsymbol a$ is reset to zero. New Laplace-Yukawa pairs and auxiliary Yukawa sources on an enlarged box also start with zero coefficients, preserving the LPB solution.

\subsubsection{Charge continuation and damped Picard iteration}
\label{subsec:gauss-continuation}

\paragraph{Outer loop}
Set $\tau_0=0$ and $\widetilde u_{s,0}=\widetilde u_{s,L}$. At level $n$, the normalized potential $\widetilde u_{s,\tau_n}$ and increment parameter $\delta_\tau$ give the next charge fraction,
\begin{equation}
 \tau_{n+1}=\min\left\{1,\ \tau_n+
 \frac{\delta_\tau}{\max\{1,\max_{x\in X_\Gamma}
 |\widetilde u_{s,\tau_n}(x)|\}}\right\},\qquad \delta_\tau=4.
 \label{eq:gauss-charge-level}
\end{equation}
At $\tau=\tau_{n+1}$, $W_s$ is updated using $[\sinh(\tau\widetilde u_{s,\tau_n}(x))/\tau]^2$ in place of the summand in \eqref{eq:npb-solvent-scales} and held fixed throughout the inner loop.

\paragraph{Inner loop}
At fixed centers and widths, Picard iteration updates the coefficient vector $\boldsymbol\gamma=(\boldsymbol c_{\mathcal I}^\top,\boldsymbol a^\top)^\top$. Here $\mathcal I$ indexes the coefficients $\boldsymbol c_{\mathcal I}$ of new pairs, auxiliary sources, and selected LPB sources far from $\Gamma$. At iteration $k$, the current potential $\widetilde u_s^{(k)}$ determines the target vector $\boldsymbol q_{\rm tar}^{(k)}$ for $Q(X_v)\boldsymbol a$,
\begin{equation}
 \boldsymbol q_{\rm tar}^{(k)}=
 -\bigl(\mathcal N_{\kappa,\tau}(\widetilde u_s^{(k)}(x))\bigr)_{x\in X_v}.
 \label{eq:gauss-picard-source}
\end{equation}

For this fixed target, the weighted residual vector $\boldsymbol R_\tau^{(k)}$ and coefficient matrix $C$ follow from \eqref{eq:mfs-weighted-system},
\begin{equation}
 \begin{aligned}
 \boldsymbol R_\tau^{(k)}&=
 \begin{bmatrix}
 W_L(A\boldsymbol c^{(k)}+B\boldsymbol a^{(k)}-\boldsymbol b)\\
 W_s(Q(X_v)\boldsymbol a^{(k)}-\boldsymbol q_{\rm tar}^{(k)})
 \end{bmatrix},\\
 C&=\begin{bmatrix}W_LA_{\mathcal I}&W_LB\\0&W_sQ(X_v)\end{bmatrix},
 \qquad B=\begin{bmatrix}-P(X_\Gamma)\\
 -\epsilon_s\partial_n P(X_\Gamma)\\P(X_b)\end{bmatrix}.
 \end{aligned}
 \label{eq:amfs-particular-blocks}
\end{equation}
Here $A_{\mathcal I}$ contains the columns of $A$ indexed by $\mathcal I$, and $B$ accounts for the particular solution in \eqref{eq:npb-adjusted-traces}. The coefficient correction $\Delta\boldsymbol\gamma$ solves
\begin{equation}
 \min_{\Delta\boldsymbol\gamma}
 \|\boldsymbol R_\tau^{(k)}+C\Delta\boldsymbol\gamma\|_2^2
 +\mu\|D_c\Delta\boldsymbol\gamma\|_2^2,\qquad \mu=2\times10^{-7},
 \label{eq:gauss-picard-fit}
\end{equation}
where $\mu$ controls regularization and $D_c$ is diagonal with the column norms of $C$. At each level, all Picard steps reuse a single Cholesky factorization of $C^\top C+\mu D_c^2$ since $C$ remains fixed.

For $\boldsymbol\gamma^{(k+1)}=\boldsymbol\gamma^{(k)} +\sigma\Delta\boldsymbol\gamma$, damping factors $\sigma=1,1/2,\ldots$ are tested until $\|\boldsymbol R_\tau\|_2^2$ decreases. Each trial updates the ionic response. Each level ends after 15 steps or earlier if the relative loss decrease falls below $10^{-7}$ or the line search fails. The last accepted coefficients initialize the next level.

\subsubsection{Adaptive basis enrichment and joint optimization}
\label{subsec:npb-enrichment}

\paragraph{Basis allocation}
After the full-charge Picard solve, $W_s$ is updated and fixed. The interface and solvent residual norms $R_\Gamma$ and $R_s$ determine $\omega_p$,
\begin{equation}
 R_\Gamma=\sqrt{\lambda_u\mathcal L_u+\lambda_d\mathcal L_d},
 \qquad R_s=\|W_s\boldsymbol r_s\|_2,\qquad
 \omega_p=\frac{R_s}{R_\Gamma+R_s},
 \label{eq:gauss-growth-norms}
\end{equation}
where $\omega_p$ is the target fraction of particular solutions for $R_\Gamma+R_s>0$. 
Let $K$ denote the maximum number of basis functions added per round. Approximately $\omega_p K$ particular solution basis functions are selected using \eqref{eq:gauss-source-selection} with $-r_s$ as the target.
The remaining basis functions are added in Laplace-Yukawa pairs. The interface anchors are selected by WFPS with weights $E_i$ defined in \eqref{eq:mfs-add-residual}, and the corresponding source centers are generated according to \eqref{eq:amfs-offset-pair}, subject to the geometric constraints in \eqref{eq:mfs-source-feasibility}.
The coefficients of all newly added basis functions are initialized to zero.

\paragraph{Joint optimization}
The block LM method~\cite{levenberg1944method,marquardt1963algorithm} minimizes $\mathcal L_{\rm phys}$ over $\Theta_N\in\mathcal A$ with $d_j$ bounded as in Section~\ref{subsec:gauss-initialization}. All coefficients, centers, and Gaussian shape parameters are partitioned into blocks according to the spatial proximity of the basis function centers. At each iteration, the parameter blocks are optimized sequentially, with the remaining blocks temporarily held fixed.

Let $\boldsymbol\theta$ denote the parameter vector of the current block and $\boldsymbol R_1$ the weighted training residual vector at full charge. Its Jacobian with respect to $\boldsymbol\theta$ is $J_{\boldsymbol\theta}$.
With the other blocks fixed, the increment $\Delta\boldsymbol\theta$ solves
\begin{equation}
 (J_{\boldsymbol\theta}^\top J_{\boldsymbol\theta}+\nu I)
 \Delta\boldsymbol\theta=-J_{\boldsymbol\theta}^\top\boldsymbol R_1,
 \qquad J_{\boldsymbol\theta}=\partial\boldsymbol R_1/\partial\boldsymbol\theta,
 \label{eq:npb-block-lm}
\end{equation}
where $\nu>0$ is the damping parameter and $I$ the identity matrix. A feasible step requires positive predicted and actual loss reductions. Otherwise, $\nu$ is increased up to its limit, leaving the block unchanged on failure.

\paragraph{Stopping criteria}
The total basis count $N$ and validation loss $\mathcal L_{\rm val}$ before enrichment ($-$) and after one sweep ($+$) must satisfy
\begin{equation}
 \frac{\mathcal L_{\rm val}^- - \mathcal L_{\rm val}^+}
      {\mathcal L_{\rm val}^-}>
 \frac{N^+-N^-}{N^-}
 \label{eq:gauss-growth-test}
\end{equation}
for further enrichment. Otherwise, only LM updates continue. The full-charge Picard solution sets the initial validation minimum. The block LM optimization terminates after 40 iterations or when the validation loss fails to improve for five consecutive iterations.

\begin{algorithm}[!ht]
\caption{Adaptive solution of the NPB equation}
\label{alg:methods}
\small
\algrenewcommand\algorithmicrequire{\textbf{Input}}
\algrenewcommand\algorithmicensure{\textbf{Output}}
\begin{algorithmic}[1]
 \Require PB data, LPB settings from Section~\ref{subsec:lpb-optimization}, and enrichment limit $K$.
 \Ensure Optimized full-charge parameters $\Theta_N$.
 \State Run Algorithm~\ref{alg:lpb-adaptive-training} on $D$, then fix the nonlinear training and validation sets.
 \For{$n=0,1,\ldots$ starting from $\tau_0=0$}
   \State Compute $\tau=\tau_{n+1}$ by \eqref{eq:gauss-charge-level} and update $W_s$.
   \State If $n=0$, initialize the basis as in Section~\ref{subsec:gauss-initialization} with $\boldsymbol a=\boldsymbol 0$.
   \State Factorize $C^\top C+\mu D_c^2$ once.
   \For{each Picard step at $\tau$ (up to 15)}
     \State Update the target by \eqref{eq:gauss-picard-source}, solve \eqref{eq:gauss-picard-fit}, and damp the step.
   \EndFor
   \State Retain the accepted coefficients. If $\tau=1$, exit the outer loop.
 \EndFor
 \State Fix the updated $W_s$ and validate the full-charge Picard solution.
 \For{each LM iteration (up to 40)}
 \State Enrich the basis according to \eqref{eq:gauss-growth-norms} before the first LM iteration and thereafter only if \eqref{eq:gauss-growth-test} holds.
   \State Update all blocks by \eqref{eq:npb-block-lm} and apply the validation stopping rule.
 \EndFor
 \State \Return the parameters with the lowest validation loss.
\end{algorithmic}
\end{algorithm}

\section{Numerical experiments}
\label{sec:numerical-experiments}
AMFSNet is compared with XPPBE~\cite{achondo2025xppbe}, IONet~\cite{wu2024ionet}, and INN~\cite{wu2022inn} in terms of accuracy and computational cost for both LPB and NPB problems.

\subsection{Experimental setup}
\label{subsec:exp-setup}

Several software packages have been developed for molecular surface mesh generation, including MSMS~\cite{sanner1996reduced}, TMSmesh~\cite{chen2011tmsmesh}, and NanoShaper~\cite{decherchi2013nanoshaper}. In this study, MSMS~\cite{sanner1996reduced} is used to triangulate the Born ion (BI) and the sphere with an off-center charge (OCC). The eight molecular surfaces are generated using NanoShaper~\cite{decherchi2013nanoshaper}. For each case in Table~\ref{tab:exp-cases}, the networks are trained separately with the same PQR data, surface mesh, domain, and boundary values $g_B$ from \eqref{eq:pb-mdh-data}.
With $\epsilon_m=2$, $\epsilon_s=80$, and $T=300~\mathrm{K}$, $\kappa=0.125~\text{\AA}^{-1}$ corresponds to a bulk concentration $c_\infty\approx0.14827~\mathrm{mol\,L^{-1}}$ per ionic species by \eqref{eq:pb-debye-parameter}.

\begin{table}[!htbp]
\centering
\caption{Atomic sites $N_q$, mesh vertices $V$ and triangles $F$, outer radius $R_D$ for LPB, and reference polar solvation free energies $W_*$ ($\mathrm{kcal/mol}$).}
\label{tab:exp-cases}
\small
\setlength{\tabcolsep}{3.5pt}
\renewcommand{\arraystretch}{1.06}
\begin{tabular*}{\linewidth}{@{\extracolsep{\fill}}lrrrrrr@{}}
\toprule
Case & $N_q$ & $V$ & $F$ & $R_D$ (\AA) & $W_*^{\mathrm{LPB}}$ & $W_*^{\mathrm{NPB}}$ \\
\midrule
BI   & 1       & 460      & 916       & 4.001  & $-81.171$     & $-81.665$ \\
OCC  & 2       & 460      & 916       & 4.001  & $-101.455$    & $-102.508$ \\
\midrule
ARG  & 27      & 7216   & 14428   & 9.466  & $-129.214$    & $-129.708$ \\
ADP  & 39      & 11498  & 22992   & 12.142 & $-258.701$    & $-259.578$ \\
1V4Z & 266     & 16294  & 32584   & 22.159 & $-260.671$    & $-263.190$ \\
1pgb & 855     & 17678  & 35352   & 24.671 & $-474.099$    & $-483.245$ \\
9ant & 951     & 26012  & 52020   & 34.427 & $-4\,636.269$ & $-4690.003$ \\
1ubq & 1\,231  & 22692  & 45380   & 28.965 & $-560.560$    & $-574.303$ \\
1lyz & 1\,960  & 32542  & 65080   & 33.883 & $-928.279$    & $-948.994$ \\
1RMP & 3\,478  & 51944  & 103888  & 35.795 & $-1\,492.055$ & $-1519.969$ \\
\bottomrule
\end{tabular*}
\end{table}

Standalone LPB calculations use a spherical domain of radius $R_D$. On BI and OCC, the networks and the boundary element solver AFMPB~\cite{lu2010afmpb} are evaluated against analytical solutions. For the eight molecules, AFMPB provides the LPB references on finer meshes generated independently by increasing the NanoShaper resolution to obtain approximately 16 times the original number of triangles. Each NPB problem and its LPB predictor use the cube $D=[-35.2,35.2]^3$ in angstroms. The finite difference solver APBS~\cite{jurrus2018apbs} provides the NPB references on a uniform Cartesian grid with $513^3$ nodes and a spacing of $0.1375$~\AA.

The three baselines use their official implementations. To reduce the relatively large approximation errors observed with the default INN architecture, the hidden-layer widths of the solute and solvent branches are increased to 100 and 200 neurons, respectively. This adjustment also ensures that the number of trainable parameters in INN is of the same order of magnitude as that in XPPBE and IONet. Since the default INN configuration employs relatively few training points in each subdomain, the number of training points per subdomain is increased tenfold to further improve approximation accuracy. XPPBE uses its LPB training settings for NPB, with $\sinh u_s$ replacing the approximation in the nonlinear example. The original optimizers and all other default hyperparameters are retained.

The same LPB training settings are used for standalone calculations and for the initial prediction in NPB problems. At initialization, each branch contains at most $K_{\rm init}=\min\{10\,000,\lfloor 0.2S_v\rfloor\}$ sources per layer, where $S_v$ denotes the effective number of surface vertices. The first-layer offset $d_{\rm far}$ and the minimum distance $d_{\min}$ are given by \eqref{eq:mfs-background-depth}. The second-layer offset is set to $d_{\rm near}=\max\{1.5d_{\min},h_\Gamma\}$. Adam is run for up to $T_{\max}=1\,000$ epochs with a maximum mini-batch size of $B_s=4\,096$ interface points. The learning rate is reduced from $10^{-3}$ to $10^{-5}$ by cosine annealing. Whenever the enrichment criterion in \eqref{eq:mfs-stall} is met during the first 800 epochs, at most $K_{\rm add}=1\,000$ interface anchors are selected. For NPB problems, the charge increment parameter is set to $\delta_\tau=4$. At each charge level, up to 15 damped Picard iterations are performed with a regularization parameter of $\mu=2\times10^{-7}$ and a relative loss reduction tolerance of $10^{-7}$. At full charge, each enrichment round adds at most $K=1\,000$ fundamental and particular solution basis functions in total. All network parameters are jointly optimized by block LM for at most 40 iterations, with early stopping if the best validation loss does not decrease for five consecutive iterations.

During LPB training, $X_\Gamma$ is resampled at each Adam epoch as in Section~\ref{subsec:mfs-optimization}, while the $10000$ points in $X_b$ remain fixed. After LPB prediction, the nonlinear training and validation sets are generated once and held fixed as described in Section~\ref{subsec:npb-optimization}. Training uses $2F$ interface points and the solvent points retained from $N_{\rm bulk}$ bulk samples and $20\,000$ near-interface candidates. Validation uses $10000$ interface, $20000$ solvent, and $3000$ outer boundary points. The parameters with the lowest validation loss among the full-charge Picard solution and all LM iterates are retained.

Experiments run on Ubuntu 18.04 with a 3.1~GHz Intel Core i9-7940X CPU and an NVIDIA GeForce RTX 2080 GPU. The project repository is \mbox{\url{https://github.com/lianbobo/AMFSNet}}.

\subsection{Evaluation metrics}
\label{subsec:exp-metrics}

All four networks share the same test sets, marked by a superscript $t$. The interface set $X_\Gamma^t=\mathcal V$ contains all original mesh vertices. The boundary set $X_b^t$ comprises the outer sphere vertices for LPB and $60000$ APBS grid nodes for NPB, with $10000$ from the interior of each box face. The solvent set $X_s^t$ contains $100000$ grid nodes in $\Omega_s$. All grid samples are drawn uniformly without replacement.

The interface and boundary residuals in \eqref{eq:mfs-residuals} are evaluated on the test sets. Normalizing the potential and normal dielectric flux jumps by the data in \eqref{eq:pb-regularized-jumps} gives
\begin{equation}
 J_u=\frac{\|r_u\|_{2,X_\Gamma^t}}{\|G\|_{2,X_\Gamma^t}},
 \qquad
 J_d=\frac{\|r_d\|_{2,X_\Gamma^t}}
           {\|\epsilon_m\partial_n G\|_{2,X_\Gamma^t}}.
 \label{eq:exp-jumps}
\end{equation}
To avoid division by small boundary values, the discrepancy on $\partial D$ is measured by the root-mean-square (RMS) residual. With $f$ from \eqref{eq:pb-nonlinear-solvent}, the boundary and solvent equation residuals are reported as
\begin{align}
 B_g&=\frac{\|r_b\|_{2,X_b^t}}{\sqrt{|X_b^t|}},\label{eq:exp-boundary}\\
 \mathcal R_s&=
 \frac{\|-\Delta\widetilde u_s+\kappa^2 f(\widetilde u_s)\|_{2,X_s^t}}
      {\sqrt{|X_s^t|}}.
 \label{eq:exp-solvent}
\end{align}
For AMFSNet, the LPB solvent residual vanishes identically and the NPB residual is evaluated analytically using \eqref{eq:npb-strong-residual}.

A superscript $*$ denotes a reference potential. For molecular LPB problems, AFMPB provides the reaction potential at each atomic site. Each original vertex $x\in X_\Gamma^t$ is projected onto the closest point on the refined mesh. Barycentric interpolation of the nodal potentials on the corresponding triangle gives the reference total potential $u_\Gamma^*(x)$.
For NPB problems, a local quadratic polynomial is fitted by weighted least squares to APBS potentials at nearby solvent nodes and evaluated at $x$ to obtain $u_\Gamma^*(x)$. This one-sided fit avoids interpolation across the jump in the normal derivative at $\Gamma$~\cite{harris2017numerical}. At each atomic site, the same procedure is applied to the difference between the solvated and uniform-dielectric potentials at nearby solute nodes to recover the reaction potential.

The total solvent potential is compared with the reference at the nodes used for $\mathcal R_s$. For NPB, $u_s^*$ is read directly from the APBS grid. The RMS error is
\begin{equation}
 \mathcal R_s^{v}=
 \frac{\|\widetilde u_s-u_s^*\|_{2,X_s^t}}{\sqrt{|X_s^t|}}.
 \label{eq:exp-solvent-potential}
\end{equation}
The units are $k_BT/e$ for $B_g$ and $E_s^{\mathrm{RMS}}$ and $(k_BT/e)\,\text{\AA}^{-2}$ for $\mathcal R_s$.

The atomic test set $X_q^t=\{x_i\}_{i=1}^{N_q}$ includes sites with zero charge. On $X_\Gamma^t$, the two branch estimates are averaged. The predicted and reference reaction potentials on the interface are
\begin{equation}
 \widetilde\psi_\Gamma=\tfrac12\bigl(\widetilde u_m^h+\widetilde u_s-G\bigr),
 \qquad \psi_\Gamma^*=u_\Gamma^*-G .
 \label{eq:exp-mean-reaction}
\end{equation}
The relative $L_2$ errors at the atomic sites and on the interface are
\begin{align}
 E_q&=\frac{\|\widetilde u_m^h-u_m^{h,*}\|_{2,X_q^t}}
           {\|u_m^{h,*}\|_{2,X_q^t}},\label{eq:exp-atom}\\
 E_\Gamma&=\frac{\|\widetilde\psi_\Gamma-\psi_\Gamma^*\|_{2,X_\Gamma^t}}
                {\|\psi_\Gamma^*\|_{2,X_\Gamma^t}}.\label{eq:exp-fields}
\end{align}
The same Coulomb potential $G$ is added to both reaction potentials to obtain $\widetilde u_\Gamma$ and $u_\Gamma^*$. Thus the absolute error shown in the surface maps satisfies
\begin{equation}
 d_\Gamma(x)=|\widetilde u_\Gamma(x)-u_\Gamma^*(x)|
            =|\widetilde\psi_\Gamma(x)-\psi_\Gamma^*(x)|,
 \quad x\in X_\Gamma^t .
 \label{eq:exp-map}
\end{equation}
Since the relative errors differ only in their normalization, the interface comparison uses $E_\Gamma$ alone.

For the networks, the LPB polar solvation free energy $W$ is obtained from the charge-weighted sum of the atomic reaction potentials. For NPB, $W$ also includes an integral over $\Omega_s$ accounting for the ionic response~\cite{zhao2024nonlinearenergy}. The relative error is
\begin{equation}
 E_W=\frac{|W-W_*|}{|W_*|}.
 \label{eq:exp-energy}
\end{equation}
The normalized jumps and relative errors are reported as percentages. Model size $M$ counts all stored parameters (Section~\ref{subsec:mfs-representation}). Network optimization times in seconds exclude mesh generation, reference calculations, and final evaluation.

\subsection{Numerical results for the LPB equation}
\label{subsec:exp-linear}

\subsubsection{Spherical benchmarks with analytical solutions}
\label{subsubsec:exp-spheres}

The BI and OCC benchmarks~\cite{achondo2025xppbe} isolate the effect of charge location. Both spheres are centered at the origin and have a nominal radius of $1$~\AA. A unit positive charge is placed at the center for BI and at $(0.45,0,0)$~\AA\ for OCC. The additional neutral site in the OCC file defines the sphere.
The analytical solutions decay at infinity~\cite{kirkwood1934zwitterions}. The BI potential follows from spherical symmetry, and the OCC potential is evaluated using the first 20 terms of the Kirkwood expansion.

\begin{table}[!ht]
\centering
\caption{LPB results for BI and OCC relative to the analytical solutions. Dashes mark unavailable or inapplicable entries. In Tables~\ref{tab:exp-spheres}--\ref{tab:exp-fields}, boldface marks the lowest value in each column for each case at the precision shown.}
\label{tab:exp-spheres}
\begingroup
\fontsize{10}{11.2}\selectfont
\setlength{\tabcolsep}{3.0pt}
\renewcommand{\arraystretch}{1.10}
\par\smallskip
\begin{adjustbox}{max width=\linewidth,max totalheight=0.80\textheight}
\begin{tabular}{@{}llccccccr@{\hskip 0.95em}r@{}}
\toprule
\multirow{2}{*}{Case} & \multirow{2}{*}{Method}
& \multicolumn{2}{c}{Jumps (\%)}
& \multicolumn{1}{c}{RMS}
& \multicolumn{3}{c}{Relative errors (\%)}
& \multicolumn{1}{c}{Size} & \multicolumn{1}{c}{Time}\\
\cmidrule(lr){3-4}\cmidrule(lr){5-5}\cmidrule(lr){6-8}\cmidrule(lr){9-9}\cmidrule(lr){10-10}
& & $J_u$ & $J_d$ & $B_g$ & $E_q$ & $E_\Gamma$ & $E_W$ & \multicolumn{1}{c}{$M$} & \multicolumn{1}{c}{(s)}\\
\midrule
\multirow{5}{*}{BI} & AMFSNet & {\boldmath $0.228$} & {\boldmath $0.0145$} & {\boldmath $4.14\!\times\!10^{-5}$} & $0.246$ & $0.132$ & $0.246$ & {\boldmath $2\,960$} & $58.6$ \\
 & XPPBE & $0.488$ & $0.113$ & $2.55\!\times\!10^{-3}$ & $0.544$ & $0.261$ & $0.544$ & $346\,002$ & $8\,329$ \\
 & IONet & $0.404$ & $0.0188$ & $7.02\!\times\!10^{-3}$ & $0.425$ & $0.220$ & $0.425$ & $364\,202$ & $4\,146$ \\
 & INN & $0.412$ & $0.0224$ & $1.28\!\times\!10^{-3}$ & $0.435$ & $0.225$ & $0.435$ & $303\,302$ & $6\,972$ \\
 & AFMPB & -- & -- & -- & {\boldmath $0.0726$} & {\boldmath $0.114$} & {\boldmath $0.0726$} & -- & {\boldmath $0.111$} \\
\midrule
\multirow{5}{*}{OCC} & AMFSNet & {\boldmath $0.290$} & $0.103$ & {\boldmath $5.55\!\times\!10^{-4}$} & $0.344$ & $0.173$ & $0.391$ & {\boldmath $2\,440$} & $58.3$ \\
 & XPPBE & $0.826$ & $1.38$ & $7.09\!\times\!10^{-2}$ & $1.28$ & $0.577$ & $1.38$ & $346\,002$ & $8\,730$ \\
 & IONet & $0.523$ & $0.451$ & $1.36\!\times\!10^{-2}$ & $0.548$ & $0.279$ & $0.620$ & $364\,202$ & $4\,150$ \\
 & INN & $29.5$ & {\boldmath $0.0507$} & $1.42\!\times\!10^{-3}$ & $17.2$ & $14.7$ & $22.1$ & $303\,302$ & $6\,987$ \\
 & AFMPB & -- & -- & -- & {\boldmath $0.140$} & {\boldmath $0.128$} & {\boldmath $0.151$} & -- & {\boldmath $0.169$} \\
\bottomrule
\end{tabular}
\end{adjustbox}
\endgroup
\end{table}

As shown in Table~\ref{tab:exp-spheres}, AFMPB achieves the smallest relative errors in the atomic reaction potential, interface reaction potential, and polar solvation free energy for both benchmarks.
These results support the use of AFMPB on refined molecular surface meshes to compute reference solutions for the molecular LPB problems, for which analytical solutions are unavailable.

Among the four neural network methods, AMFSNet consistently achieves the smallest $E_q$, $E_\Gamma$, and $E_W$ for both benchmarks, yielding errors closest to those of AFMPB. In particular, the relative errors in the interface reaction potential are $0.132\%$ and $0.173\%$ for BI and OCC, respectively, while the corresponding relative errors in polar solvation free energy are $0.246\%$ and $0.391\%$. AMFSNet also yields the smallest potential jump $J_u$ and
outer boundary residual $B_g$ in both cases. Although INN achieves the smallest dielectric flux jump $J_d$ for OCC, its potential jump reaches $29.5\%$, resulting in considerably larger potential and energy errors.

In terms of computational efficiency, AMFSNet requires only $2960$ and $2440$ parameters for BI and OCC, respectively, accounting for less than $1\%$ of the parameter count of any other neural network method. Moreover, AMFSNet completes both benchmarks in less than 60~s per case, achieving an approximately 70-fold speedup over IONet, the fastest of the three competing neural network methods.

\subsubsection{Real Molecular interfaces}
\label{subsubsec:exp-molecules}

\begin{table}[!ht]
\centering
\caption{LPB results for eight molecules. The AFMPB references use meshes with approximately 16 times the original number of triangles.}
\label{tab:exp-molecules}
\begingroup
\fontsize{10}{11}\selectfont
\setlength{\tabcolsep}{3.35pt}
\renewcommand{\arraystretch}{1.10}
\par\smallskip
\begin{adjustbox}{max width=\linewidth,max totalheight=0.7\textheight}
\begin{tabular}{@{}llccccccrr@{}}
\toprule
\multirow{2}{*}{Case} & \multirow{2}{*}{Method}
& \multicolumn{2}{c}{Jumps (\%)}
& \multicolumn{1}{c}{RMS}
& \multicolumn{3}{c}{Relative differences (\%)}
& \multicolumn{1}{c}{Size} & \multicolumn{1}{c}{Time}\\
\cmidrule(lr){3-4}\cmidrule(lr){5-5}\cmidrule(lr){6-8}\cmidrule(lr){9-9}\cmidrule(l){10-10}
& & $J_u$ & $J_d$ & $B_g$ & $E_q$ & $E_\Gamma$ & $E_W$ & \multicolumn{1}{c}{$M$} & $t$ (s)\\
\midrule
ARG & AMFSNet & {\boldmath $0.191$} & $0.456$ & {\boldmath $4.27\!\times\!10^{-4}$} & $0.174$ & {\boldmath $0.112$} & $0.199$ & {\boldmath $21504$} & {\boldmath $261$} \\
 & XPPBE & $0.356$ & $4.77$ & $5.95\!\times\!10^{-2}$ & $0.560$ & $0.463$ & $0.531$ & $346002$ & $27737$ \\
 & IONet & $1.41$ & $1.93$ & $1.50\!\times\!10^{-2}$ & {\boldmath $0.174$} & $0.698$ & {\boldmath $0.0227$} & $364202$ & $3139$ \\
 & INN & $18.8$ & {\boldmath $0.195$} & $3.30\!\times\!10^{-3}$ & $13.9$ & $9.33$ & $19.1$ & $303302$ & $7286$ \\
\addlinespace[2pt]
ADP & AMFSNet & {\boldmath $0.145$} & {\boldmath $0.338$} & {\boldmath $2.91\!\times\!10^{-4}$} & {\boldmath $0.105$} & {\boldmath $0.0886$} & {\boldmath $0.100$} & {\boldmath $35100$} & {\boldmath $518$} \\
 & XPPBE & $0.517$ & $5.34$ & $5.32\!\times\!10^{-2}$ & $0.431$ & $0.506$ & $0.440$ & $346002$ & $33680$ \\
 & IONet & $1.62$ & $2.84$ & $2.52\!\times\!10^{-2}$ & $0.364$ & $0.797$ & $0.557$ & $364202$ & $3133$ \\
 & INN & $27.9$ & $0.366$ & $4.94\!\times\!10^{-3}$ & $25.9$ & $14.0$ & $29.2$ & $303302$ & $7488$ \\
\addlinespace[2pt]
1V4Z & AMFSNet & {\boldmath $0.279$} & {\boldmath $0.342$} & {\boldmath $4.32\!\times\!10^{-5}$} & {\boldmath $0.619$} & {\boldmath $0.158$} & $0.734$ & {\boldmath $125596$} & {\boldmath $1113$} \\
 & XPPBE & $1.98$ & $13.8$ & $1.57\!\times\!10^{-1}$ & $1.59$ & $1.12$ & {\boldmath $0.203$} & $346002$ & $44120$ \\
 & IONet & $5.60$ & $7.50$ & $4.67\!\times\!10^{-2}$ & $1.79$ & $2.75$ & $2.23$ & $364202$ & $3829$ \\
 & INN & $10.0$ & $2.66$ & $1.45\!\times\!10^{-2}$ & $3.98$ & $4.88$ & $9.31$ & $303302$ & $6662$ \\
\addlinespace[2pt]
1pgb & AMFSNet & {\boldmath $0.465$} & {\boldmath $0.623$} & {\boldmath $7.09\!\times\!10^{-5}$} & {\boldmath $0.466$} & {\boldmath $0.234$} & $1.43$ & {\boldmath $129300$} & {\boldmath $1035$} \\
 & XPPBE & $2.41$ & $30.5$ & $2.25\!\times\!10^{-1}$ & $0.895$ & $1.33$ & {\boldmath $0.471$} & $346002$ & $56265$ \\
 & IONet & $7.61$ & $14.6$ & $9.24\!\times\!10^{-2}$ & $3.85$ & $3.68$ & $0.837$ & $364202$ & $3261$ \\
 & INN & $13.2$ & $4.46$ & $1.44\!\times\!10^{-2}$ & $6.21$ & $6.38$ & $21.8$ & $303302$ & $7099$ \\
\addlinespace[2pt]
9ant & AMFSNet & {\boldmath $0.313$} & {\boldmath $0.538$} & {\boldmath $1.76\!\times\!10^{-4}$} & {\boldmath $0.639$} & {\boldmath $0.157$} & $0.679$ & {\boldmath $155088$} & {\boldmath $1509$} \\
 & XPPBE & $1.00$ & $29.9$ & $3.45\!\times\!10^{-1}$ & $1.13$ & $0.646$ & {\boldmath $0.513$} & $346002$ & $45192$ \\
 & IONet & $2.49$ & $24.0$ & $1.88\!\times\!10^{-1}$ & $1.46$ & $1.21$ & $1.14$ & $364202$ & $3231$ \\
 & INN & $2.39$ & $7.76$ & $3.63\!\times\!10^{-2}$ & $1.93$ & $1.21$ & $1.12$ & $303302$ & $7332$ \\
\addlinespace[2pt]
1ubq & AMFSNet & {\boldmath $0.712$} & {\boldmath $0.763$} & {\boldmath $8.31\!\times\!10^{-5}$} & {\boldmath $3.26$} & {\boldmath $0.363$} & $1.93$ & {\boldmath $147792$} & {\boldmath $1315$} \\
 & XPPBE & $3.94$ & $23.6$ & $1.03\!\times\!10^{-1}$ & $5.98$ & $2.17$ & $0.721$ & $346002$ & $71196$ \\
 & IONet & $14.6$ & $17.3$ & $9.04\!\times\!10^{-2}$ & $17.7$ & $7.28$ & {\boldmath $0.540$} & $364202$ & $3269$ \\
 & INN & $17.6$ & $5.72$ & $2.68\!\times\!10^{-2}$ & $13.9$ & $8.55$ & $16.6$ & $303302$ & $7296$ \\
\addlinespace[2pt]
1lyz & AMFSNet & {\boldmath $0.519$} & {\boldmath $0.973$} & {\boldmath $8.91\!\times\!10^{-5}$} & {\boldmath $1.07$} & {\boldmath $0.257$} & {\boldmath $1.60$} & {\boldmath $157048$} & {\boldmath $1947$} \\
 & XPPBE & $3.59$ & $43.3$ & $3.82\!\times\!10^{-1}$ & $1.75$ & $2.02$ & $3.03$ & $346002$ & $48689$ \\
 & IONet & $8.74$ & $29.0$ & $1.09\!\times\!10^{-1}$ & $4.64$ & $4.18$ & $2.01$ & $364202$ & $4068$ \\
 & INN & $33.1$ & $8.43$ & $3.86\!\times\!10^{-2}$ & $20.1$ & $16.2$ & $68.3$ & $303302$ & $7019$ \\
\addlinespace[2pt]
1RMP & AMFSNet & {\boldmath $0.612$} & {\boldmath $1.04$} & {\boldmath $2.01\!\times\!10^{-4}$} & {\boldmath $0.787$} & {\boldmath $0.303$} & {\boldmath $1.24$} & {\boldmath $204704$} & $4569$ \\
 & XPPBE & $3.74$ & $29.3$ & $1.87\!\times\!10^{-1}$ & $7.08$ & $2.03$ & $1.70$ & $346002$ & $85197$ \\
 & IONet & $9.14$ & $29.3$ & $1.23\!\times\!10^{-1}$ & $8.79$ & $4.48$ & $14.0$ & $364202$ & {\boldmath $4319$} \\
 & INN & $8.57$ & $13.1$ & $4.75\!\times\!10^{-2}$ & $4.58$ & $4.15$ & $6.21$ & $303302$ & $7826$ \\
\bottomrule
\end{tabular}
\end{adjustbox}
\endgroup
\end{table}

The eight molecular test cases further evaluate the performance of AMFSNet on complex molecular interfaces with varying geometries and charge distributions. As shown in Table~\ref{tab:exp-molecules}, AMFSNet achieves the smallest potential jump $J_u$ and outer boundary residual $B_g$ for all eight molecules, as well as the smallest
dielectric flux jump $J_d$ in seven of the eight cases. These results demonstrate the effectiveness of AMFSNet in
satisfying both the interface and outer boundary conditions for complex molecular geometries. AMFSNet also achieves the lowest relative errors in the atomic and interface reaction potentials in seven and eight cases, respectively.
In particular, the mean interface reaction potential error $E_\Gamma$ is only $0.209\%$, compared with $1.29\%$ for
XPPBE, $3.13\%$ for IONet, and $8.09\%$ for INN. For the polar solvation free energy, AMFSNet achieves accuracy comparable to that of XPPBE, with mean relative errors of $0.989\%$ and $0.951\%$, respectively.

In terms of network compactness, AMFSNet requires approximately $122000$ parameters per molecule on average, corresponding to only $36.1\%$ of the average parameter count of the other three neural network methods. Meanwhile, AMFSNet achieves the shortest optimization time in seven of the eight cases. Across the seven molecules with complete timing records, the mean optimization time is $1605$~s for AMFSNet, compared with $3570$~s for IONet, $7273$~s for INN, and $53687$~s for XPPBE. The variation in the optimization time of AMFSNet across different molecules can be attributed in part to its adaptive basis enrichment strategy. Larger molecules generally exhibit more complex molecular interfaces and require more basis functions to resolve local variations in the electrostatic potential. Consequently, the number of parameters increases from $21504$ for ARG to $204704$ for 1RMP, representing a nearly tenfold increase, with a corresponding increase in optimization time. This flexibility allows AMFSNet to maintain high approximation accuracy as molecular size and geometric complexity increase. For the three largest molecules, 1ubq, 1lyz, and 1RMP, the relative interface reaction potential errors of AMFSNet remain below $0.37\%$, whereas those of all three competing methods exceed $2\%$. These results highlight the advantages of adaptive basis enrichment in maintaining approximation accuracy for large molecular systems.

\begin{figure}[!htbp]
\centering
\includegraphics[width=\linewidth]{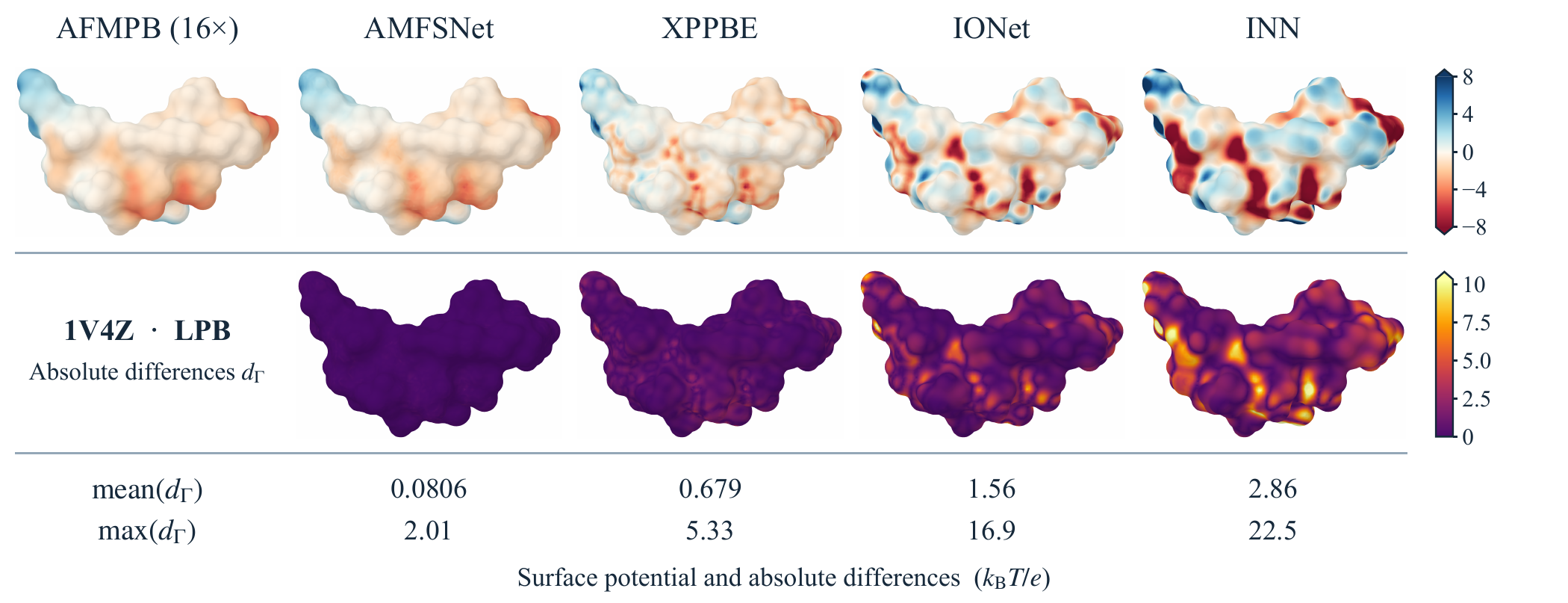}
\caption{LPB surface potentials on 1V4Z (top) and pointwise absolute errors $d_\Gamma$ relative to AFMPB (bottom), in $k_BT/e$. The error scale is capped at 10. Statistics use the untruncated errors at all surface vertices.}
\label{fig:exp-surf-l}
\end{figure}

To further illustrate the accuracy of AMFSNet in predicting surface electrostatic potentials, Fig.~\ref{fig:exp-surf-l} compares the electrostatic potential distributions and corresponding pointwise absolute errors of the four neural network methods on the molecular surface of 1V4Z. Absolute errors exceeding $10\,k_BT/e$ are displayed
using the maximum value of the color scale.
AMFSNet closely reproduces the electrostatic potential distribution of the AFMPB reference solution, capturing both
the localized positive and negative potential regions and the subtle potential variations across the molecular surface. In contrast, XPPBE exhibits localized deviations, while IONet and INN produce pronounced potential fluctuations in several regions where the reference potential varies only slightly.
As illustrated by the absolute error maps in the lower row, AMFSNet maintains consistently small errors over most of the molecular surface. The mean absolute error of AMFSNet is $0.0806\,k_BT/e$, compared with $0.679$, $1.56$, and
$2.86\,k_BT/e$ for XPPBE, IONet, and INN, respectively. Moreover, AMFSNet achieves the smallest maximum absolute
error of $2.01\,k_BT/e$. Compared with XPPBE, the second-best method, AMFSNet reduces the mean and maximum absolute errors by $88.1\%$ and $62.3\%$, respectively. These results further demonstrate the ability of AMFSNet to accurately capture spatial variations in electrostatic potentials while effectively controlling localized approximation errors on complex molecular surfaces.

\subsection{Numerical results for the NPB equation}
\label{subsec:exp-nonlinear}

\begin{table}[!htbp]
\centering
\caption{NPB results for two spheres and eight molecules. Reference potentials and energies are computed by APBS on a $513^3$ grid.}
\label{tab:exp-fields}
\begingroup
\fontsize{10}{11}\selectfont
\setlength{\tabcolsep}{2.65pt}
\renewcommand{\arraystretch}{1.12}
\par\smallskip
\begin{adjustbox}{max width=\linewidth,max totalheight=0.80\textheight}
\begin{tabular}{@{}llccccccccrr@{}}
\toprule
\multirow{2}{*}{Case} & \multirow{2}{*}{Method}
& \multicolumn{2}{c}{Jumps (\%)}
& \multicolumn{3}{c}{RMS values}
& \multicolumn{3}{c}{Relative errors (\%)}
& \multicolumn{1}{c}{Model size} & \multicolumn{1}{c}{Time}\\
\cmidrule(lr){3-4}\cmidrule(lr){5-7}\cmidrule(lr){8-10}\cmidrule(lr){11-11}\cmidrule(l){12-12}
& & $J_u$ & $J_d$ & $B_g$ & $\mathcal R_s$ & $\mathcal R_s^{v}$ & $E_q$ & $E_\Gamma$ & $E_W$ & \multicolumn{1}{c}{$M$} & $t$ (s)\\
\midrule
\multirow{4}{*}{BI} & AMFSNet & {\boldmath $0.412$} & {\boldmath $0.0736$} & {\boldmath $2.44\!\times\!10^{-9}$} & {\boldmath $2.37\!\times\!10^{-5}$} & {\boldmath $1.66\!\times\!10^{-4}$} & $0.0960$ & {\boldmath $0.189$} & $0.171$ & {\boldmath $12242$} & {\boldmath $65.3$} \\
 & XPPBE & $0.471$ & $0.594$ & $2.97\!\times\!10^{-3}$ & $4.44\!\times\!10^{-2}$ & $6.77\!\times\!10^{-2}$ & $0.140$ & $0.346$ & $0.141$ & $346002$ & $6260$ \\
 & IONet & $0.431$ & $0.118$ & $4.26\!\times\!10^{-2}$ & $2.08\!\times\!10^{-2}$ & $1.12\!\times\!10^{-1}$ & {\boldmath $0.0226$} & $0.265$ & {\boldmath $0.0498$} & $364202$ & $4203$ \\
 & INN & $0.413$ & $0.120$ & $8.69\!\times\!10^{-3}$ & $4.72\!\times\!10^{-3}$ & $4.14\!\times\!10^{-2}$ & $0.0687$ & $0.217$ & $0.123$ & $303302$ & $4051$ \\
\midrule
\multirow{4}{*}{OCC} & AMFSNet & {\boldmath $0.475$} & $0.259$ & {\boldmath $4.27\!\times\!10^{-9}$} & {\boldmath $1.44\!\times\!10^{-4}$} & {\boldmath $1.96\!\times\!10^{-4}$} & {\boldmath $0.120$} & {\boldmath $0.201$} & {\boldmath $0.0808$} & {\boldmath $15679$} & {\boldmath $90.8$} \\
 & XPPBE & $0.720$ & $1.61$ & $3.84\!\times\!10^{-3}$ & $4.15\!\times\!10^{-1}$ & $2.78\!\times\!10^{-1}$ & $1.71$ & $1.15$ & $0.803$ & $346002$ & $6074$ \\
 & IONet & $0.576$ & $1.07$ & $9.70\!\times\!10^{-2}$ & $4.48\!\times\!10^{-2}$ & $7.51\!\times\!10^{-1}$ & $0.223$ & $0.620$ & $1.35$ & $364202$ & $2476$ \\
 & INN & $27.5$ & {\boldmath $0.203$} & $1.77\!\times\!10^{-2}$ & $1.21\!\times\!10^{-2}$ & $1.57\!\times\!10^{-1}$ & $16.7$ & $13.9$ & $21.1$ & $303302$ & $3860$ \\
\midrule
\multirow{4}{*}{ARG} & AMFSNet & {\boldmath $0.235$} & $0.481$ & {\boldmath $4.58\!\times\!10^{-9}$} & {\boldmath $6.90\!\times\!10^{-5}$} & {\boldmath $6.79\!\times\!10^{-4}$} & {\boldmath $0.0458$} & {\boldmath $0.116$} & {\boldmath $0.0566$} & {\boldmath $41144$} & {\boldmath $346.2$} \\
 & XPPBE & $0.457$ & $1.25$ & $4.20\!\times\!10^{-3}$ & $4.40\!\times\!10^{-2}$ & $1.75\!\times\!10^{-1}$ & $4.04$ & $0.540$ & $2.47$ & $346002$ & $22526$ \\
 & IONet & $1.33$ & $1.97$ & $2.38\!\times\!10^{-2}$ & $2.00\!\times\!10^{-2}$ & $5.19\!\times\!10^{-2}$ & $0.143$ & $0.674$ & $0.111$ & $364202$ & $4003$ \\
 & INN & $18.6$ & {\boldmath $0.300$} & $1.67\!\times\!10^{-2}$ & $4.40\!\times\!10^{-3}$ & $2.68\!\times\!10^{-2}$ & $13.6$ & $9.25$ & $19.1$ & $303302$ & $4179$ \\
\midrule
\multirow{4}{*}{ADP} & AMFSNet & {\boldmath $0.165$} & {\boldmath $0.346$} & {\boldmath $2.30\!\times\!10^{-8}$} & {\boldmath $5.41\!\times\!10^{-5}$} & {\boldmath $4.34\!\times\!10^{-4}$} & {\boldmath $0.0161$} & {\boldmath $0.0811$} & {\boldmath $0.0155$} & {\boldmath $71124$} & {\boldmath $1194$} \\
 & XPPBE & $0.683$ & $1.40$ & $7.88\!\times\!10^{-3}$ & $2.84\!\times\!10^{-2}$ & $1.29\!\times\!10^{-1}$ & $1.99$ & $0.354$ & $1.20$ & $346002$ & $34285$ \\
 & IONet & $1.57$ & $2.92$ & $4.73\!\times\!10^{-2}$ & $3.60\!\times\!10^{-2}$ & $8.31\!\times\!10^{-2}$ & $0.325$ & $0.764$ & $0.645$ & $364202$ & $4527$ \\
 & INN & $22.5$ & $0.549$ & $1.74\!\times\!10^{-2}$ & $4.50\!\times\!10^{-3}$ & $3.07\!\times\!10^{-2}$ & $20.1$ & $11.3$ & $23.3$ & $303302$ & $4253$ \\
\midrule
\multirow{4}{*}{1V4Z} & AMFSNet & {\boldmath $0.383$} & {\boldmath $0.360$} & {\boldmath $8.24\!\times\!10^{-8}$} & {\boldmath $6.37\!\times\!10^{-5}$} & {\boldmath $1.35\!\times\!10^{-3}$} & {\boldmath $0.0282$} & {\boldmath $0.193$} & {\boldmath $0.0218$} & {\boldmath $171436$} & {\boldmath $1473$} \\
 & XPPBE & $2.28$ & $2.65$ & $6.11\!\times\!10^{-3}$ & $1.44\!\times\!10^{-2}$ & $1.01\!\times\!10^{-1}$ & $9.45$ & $1.20$ & $2.26$ & $346002$ & $51308$ \\
 & IONet & $5.13$ & $6.70$ & $4.71\!\times\!10^{-2}$ & $1.13\!\times\!10^{-1}$ & $9.40\!\times\!10^{-2}$ & $1.39$ & $2.50$ & $2.45$ & $364202$ & $3833$ \\
 & INN & $9.72$ & $2.79$ & $2.40\!\times\!10^{-2}$ & $9.88\!\times\!10^{-3}$ & $5.62\!\times\!10^{-2}$ & $3.90$ & $4.70$ & $9.41$ & $303302$ & $5739$ \\
\midrule
\multirow{4}{*}{1pgb} & AMFSNet & {\boldmath $0.617$} & {\boldmath $0.713$} & {\boldmath $1.11\!\times\!10^{-6}$} & {\boldmath $9.06\!\times\!10^{-5}$} & {\boldmath $2.99\!\times\!10^{-3}$} & {\boldmath $0.0299$} & {\boldmath $0.305$} & {\boldmath $0.119$} & {\boldmath $172340$} & {\boldmath $1385$} \\
 & XPPBE & $3.50$ & $3.13$ & $6.01\!\times\!10^{-3}$ & $2.07\!\times\!10^{-2}$ & $9.29\!\times\!10^{-2}$ & $2.89$ & $1.66$ & $4.03$ & $346002$ & $51801$ \\
 & IONet & $8.43$ & $18.2$ & $1.31\!\times\!10^{-1}$ & $1.77\!\times\!10^{-1}$ & $2.10\!\times\!10^{-1}$ & $10.7$ & $4.08$ & $22.1$ & $364202$ & $3255$ \\
 & INN & $10.4$ & $4.63$ & $2.35\!\times\!10^{-2}$ & $2.54\!\times\!10^{-2}$ & $6.36\!\times\!10^{-2}$ & $4.01$ & $4.96$ & $13.8$ & $303302$ & $6116$ \\
\midrule
\multirow{4}{*}{9ant} & AMFSNet & {\boldmath $0.350$} & {\boldmath $0.793$} & {\boldmath $2.68\!\times\!10^{-6}$} & {\boldmath $6.77\!\times\!10^{-4}$} & {\boldmath $4.41\!\times\!10^{-3}$} & {\boldmath $0.0803$} & {\boldmath $0.167$} & {\boldmath $0.269$} & {\boldmath $210959$} & {\boldmath $2347$} \\
 & XPPBE & $0.891$ & $3.64$ & $9.04\!\times\!10^{-3}$ & $1.07\!\times\!10^{-1}$ & $3.95\!\times\!10^{-1}$ & $1.51$ & $0.453$ & $0.742$ & $346002$ & $37588$ \\
 & IONet & $3.38$ & $41.9$ & $4.25\!\times\!10^{-1}$ & $1.93\!\times\!10^{-1}$ & $5.80\!\times\!10^{-1}$ & $2.10$ & $1.61$ & $1.05$ & $364202$ & $3276$ \\
 & INN & $2.74$ & $7.27$ & $4.38\!\times\!10^{-2}$ & $8.90\!\times\!10^{-2}$ & $2.86\!\times\!10^{-1}$ & $1.03$ & $1.32$ & $3.26$ & $303302$ & $6651$ \\
\midrule
\multirow{4}{*}{1ubq} & AMFSNet & {\boldmath $1.02$} & {\boldmath $0.869$} & {\boldmath $1.44\!\times\!10^{-6}$} & {\boldmath $2.05\!\times\!10^{-4}$} & {\boldmath $4.38\!\times\!10^{-3}$} & {\boldmath $0.1000$} & {\boldmath $0.518$} & {\boldmath $0.126$} & {\boldmath $189130$} & {\boldmath $1783$} \\
 & XPPBE & $6.44$ & $3.68$ & $1.67\!\times\!10^{-2}$ & $3.25\!\times\!10^{-2}$ & $1.39\!\times\!10^{-1}$ & $31.8$ & $3.26$ & $3.50$ & $346002$ & $69931$ \\
 & IONet & $14.9$ & $17.9$ & $7.35\!\times\!10^{-2}$ & $1.90\!\times\!10^{-1}$ & $1.81\!\times\!10^{-1}$ & $17.2$ & $7.34$ & $1.70$ & $364202$ & $3306$ \\
 & INN & $15.8$ & $6.31$ & $3.36\!\times\!10^{-2}$ & $6.26\!\times\!10^{-2}$ & $1.25\!\times\!10^{-1}$ & $18.7$ & $7.65$ & $14.2$ & $303302$ & $6368$ \\
\midrule
\multirow{4}{*}{1lyz} & AMFSNet & {\boldmath $0.588$} & {\boldmath $1.11$} & {\boldmath $2.29\!\times\!10^{-6}$} & {\boldmath $3.62\!\times\!10^{-4}$} & {\boldmath $4.26\!\times\!10^{-3}$} & {\boldmath $0.0475$} & {\boldmath $0.284$} & {\boldmath $0.302$} & {\boldmath $211729$} & {\boldmath $2784$} \\
 & XPPBE & $3.52$ & $4.40$ & $1.03\!\times\!10^{-2}$ & $1.03\!\times\!10^{-1}$ & $2.65\!\times\!10^{-1}$ & $11.0$ & $1.71$ & $4.16$ & $346002$ & $54625$ \\
 & IONet & $8.48$ & $28.2$ & $1.01\!\times\!10^{-1}$ & $2.25\!\times\!10^{-1}$ & $2.85\!\times\!10^{-1}$ & $4.10$ & $4.03$ & $4.77$ & $364202$ & $4234$ \\
 & INN & $33.1$ & $8.93$ & $5.09\!\times\!10^{-2}$ & $1.35\!\times\!10^{-1}$ & $1.99\!\times\!10^{-1}$ & $20.2$ & $16.3$ & $69.0$ & $303302$ & $6628$ \\
\midrule
\multirow{4}{*}{1RMP} & AMFSNet & {\boldmath $0.811$} & {\boldmath $1.34$} & {\boldmath $3.27\!\times\!10^{-5}$} & {\boldmath $1.82\!\times\!10^{-3}$} & {\boldmath $1.10\!\times\!10^{-2}$} & {\boldmath $0.126$} & {\boldmath $0.379$} & {\boldmath $0.295$} & {\boldmath $241297$} & $5672$ \\
 & XPPBE & $9.87$ & $35.2$ & $3.90\!\times\!10^{-2}$ & $2.46\!\times\!10^{-1}$ & $4.80\!\times\!10^{-1}$ & $32.8$ & $4.72$ & $31.4$ & $346002$ & $85103$ \\
 & IONet & $9.11$ & $30.0$ & $1.21\!\times\!10^{-1}$ & $1.74\!\times\!10^{-1}$ & $3.05\!\times\!10^{-1}$ & $8.44$ & $4.35$ & $11.3$ & $364202$ & {\boldmath $4373$} \\
 & INN & $7.95$ & $13.6$ & $5.56\!\times\!10^{-2}$ & $1.39\!\times\!10^{-1}$ & $3.08\!\times\!10^{-1}$ & $4.31$ & $3.78$ & $4.79$ & $303302$ & $7829$ \\
\bottomrule
\end{tabular}
\end{adjustbox}
\endgroup
\end{table}

The preceding experiments demonstrate the effectiveness of AMFSNet in solving LPB interface problems. To account for
the nonlinear ionic response in the solvent region, the solvent branch is further augmented with particular solution
basis functions associated with Gaussian sources. The multistage optimization strategy described in Section~\ref{subsec:npb-enrichment} is employed to solve the NPB problems. Although the numerical experiments reported by Achondo et al.~\cite{achondo2025xppbe} primarily focus on LPB problems, the official XPPBE implementation also provides an example for solving the NPB equation, in which the nonlinear term $\sinh v$ is approximated by the third-order Taylor polynomial $v+v^3/6$. To ensure a consistent
comparison across all methods, this approximation is replaced by the full nonlinear term $\sinh v$ in the present experiments. The network architecture and training hyperparameters of XPPBE remain unchanged from those used in the LPB experiments.

Table~\ref{tab:exp-fields} summarizes the numerical results for the two spherical benchmarks and eight molecular test
cases, with the APBS solutions computed on a uniform Cartesian grid of $513^3$ nodes serving as references.
Consistent with the LPB results, AMFSNet achieves the smallest potential jump $J_u$, outer boundary residual $B_g$, and interface reaction potential error $E_\Gamma$ in all ten cases, as well as the smallest dielectric flux jump $J_d$ in eight cases.
A particularly notable advantage of AMFSNet is its ability to accurately resolve the nonlinear ionic response in the
solvent region. AMFSNet achieves the smallest solvent equation residual $\mathcal R_s$ and solvent potential error $\mathcal R_s^v$ in all ten cases. The corresponding mean values are $3.51\times10^{-4}$ and $2.99\times10^{-3}$, respectively, compared with $4.87\times10^{-2}$ and $1.29\times10^{-1}$ for INN, the second-best method for both metrics. These results demonstrate the effectiveness of incorporating particular solution basis functions into the solvent branch to approximate the nonlinear volume source and the corresponding electrostatic potential.

The improved approximation accuracy is also reflected in the atomic reaction potentials and polar solvation free
energies. AMFSNet achieves the smallest $E_q$ and $E_W$ in nine of the ten cases, with mean relative errors of $0.0690\%$ and $0.146\%$, respectively. In comparison, IONet, which ranks second on both metrics, yields
corresponding mean errors of $4.46\%$ and $4.55\%$. In particular, the relative error in polar solvation free energy remains below $0.31\%$ for AMFSNet across all ten cases, demonstrating its consistent accuracy across different molecular geometries and charge distributions.
Despite the additional basis functions required to represent the nonlinear ionic response, AMFSNet retains a compact
network structure and high computational efficiency. The average number of parameters is $133708$, accounting for approximately $40\%$ of the average parameter count of the other three methods. The mean optimization time is $1714$~s for AMFSNet, compared with $3749$~s for IONet, $5567$~s for INN, and $41950$~s for XPPBE.

As in the LPB experiments, the adaptive basis enrichment strategy allows the network size to vary with the complexity
of the molecular interface and the spatial distribution of the nonlinear ionic response. For 1RMP, the largest molecule considered, AMFSNet employs $241297$ parameters and requires a longer optimization time than IONet. Nevertheless, it achieves a relative solvation free energy error of only $0.295\%$, compared with $11.3\%$ for IONet, $4.79\%$ for INN, and $31.4\%$ for XPPBE. These results highlight the advantages of adaptive basis enrichment in maintaining high solution accuracy for large and complex molecular systems.

\begin{figure}[!htbp]
\centering
\includegraphics[width=\linewidth]{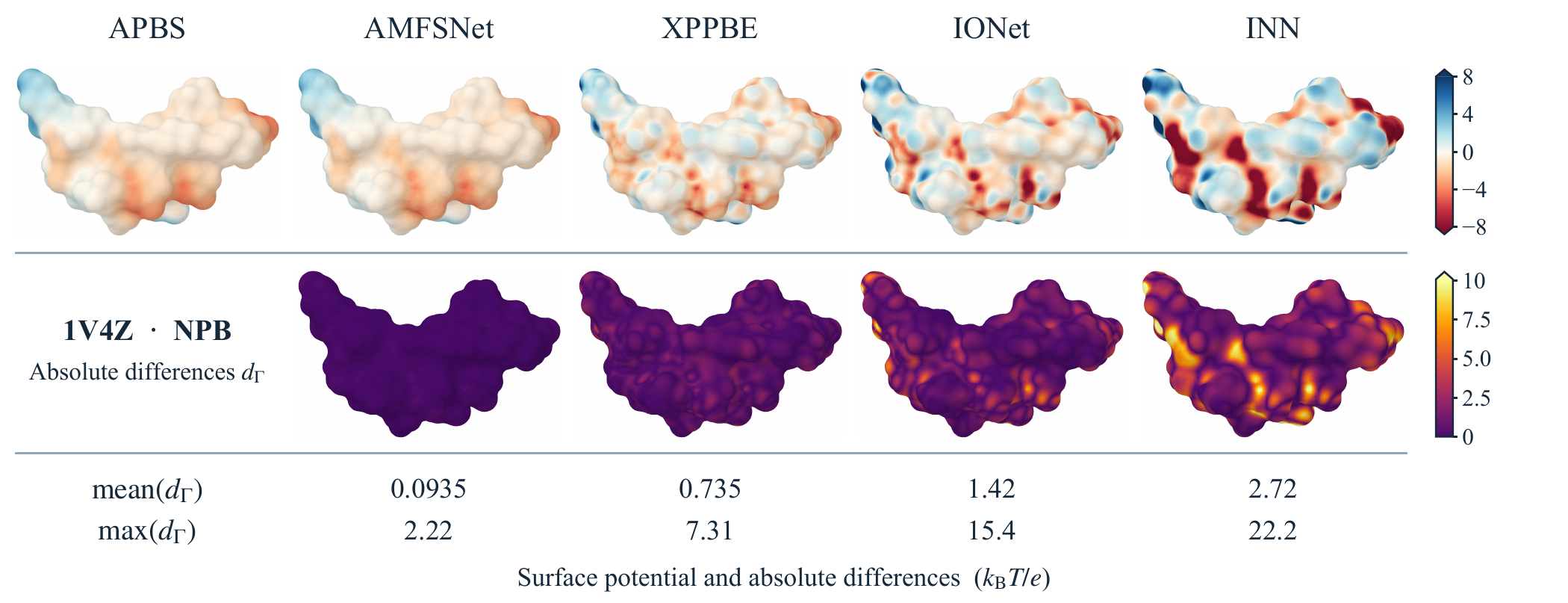}
\caption{NPB surface potentials on 1V4Z (top) and pointwise absolute errors $d_\Gamma$ relative to APBS (bottom), in $k_BT/e$. The error scale is capped at 10. Statistics use the untruncated errors at all surface vertices.}
\label{fig:exp-surf-n}
\end{figure}

For consistency with the LPB experiments, 1V4Z is again selected to visualize the surface electrostatic potential
distributions and corresponding absolute errors for the NPB problem, as shown in Fig.~\ref{fig:exp-surf-n}.
Similar to the LPB results in Fig.~\ref{fig:exp-surf-l}, AMFSNet exhibits the closest agreement with the reference
solution among the four neural network methods, accurately capturing both the overall potential distribution and
local variations across the molecular surface. The other three methods exhibit more pronounced local fluctuations, particularly in regions where the reference potential varies only slightly.
As illustrated by the absolute error maps, AMFSNet maintains substantially smaller errors over most of the molecular surface. The mean and maximum absolute errors of AMFSNet are $0.0935$ and $2.22\,k_BT/e$, respectively. These results further demonstrate that AMFSNet maintains high approximation accuracy in predicting surface electrostatic potentials when the nonlinear ionic response is taken into account.

\subsection{Solvation energy convergence}
\label{subsec:exp-convergence}

\begin{figure}[!ht]
\centering
\subfloat[Solvation energy convergence for the linearized PB equation]{
    \label{fig:convergence-lpb}
    \includegraphics[width=0.85\linewidth]{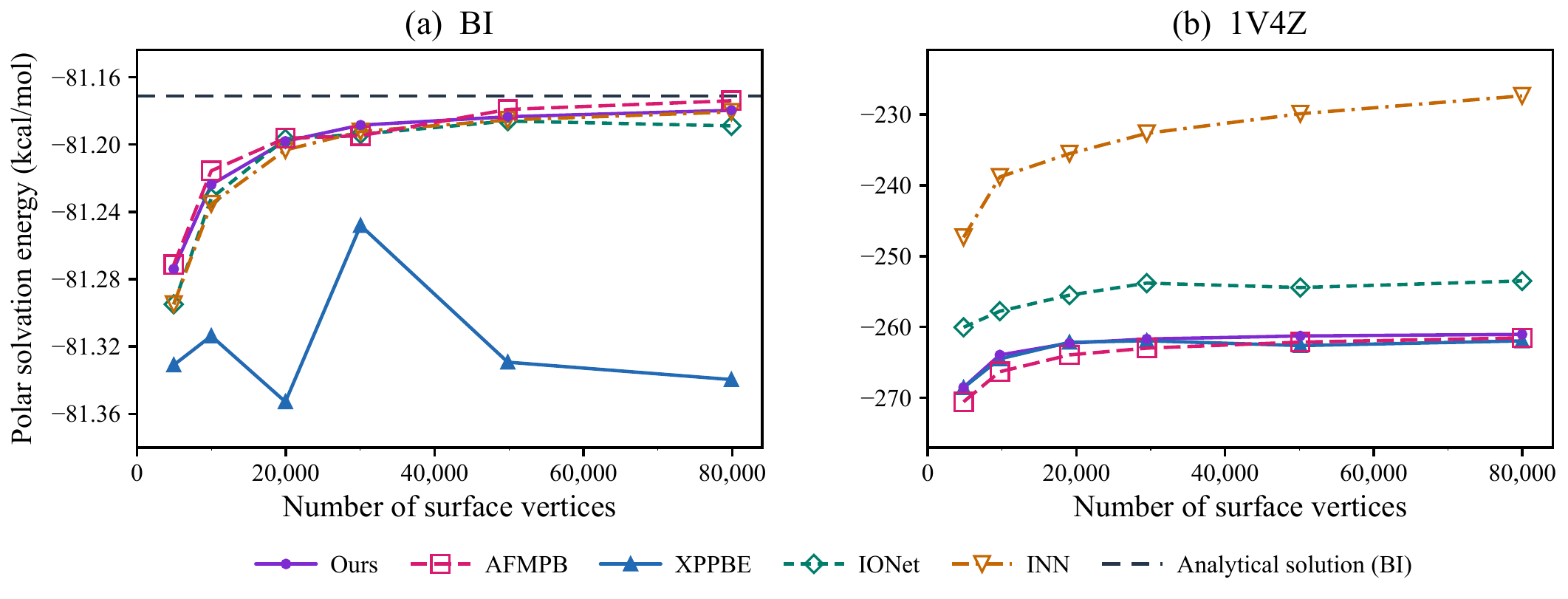}
}
\\
\subfloat[Solvation energy convergence for the nonlinear PB equation]{
    \label{fig:convergence-npb}
    \includegraphics[width=0.85\linewidth]{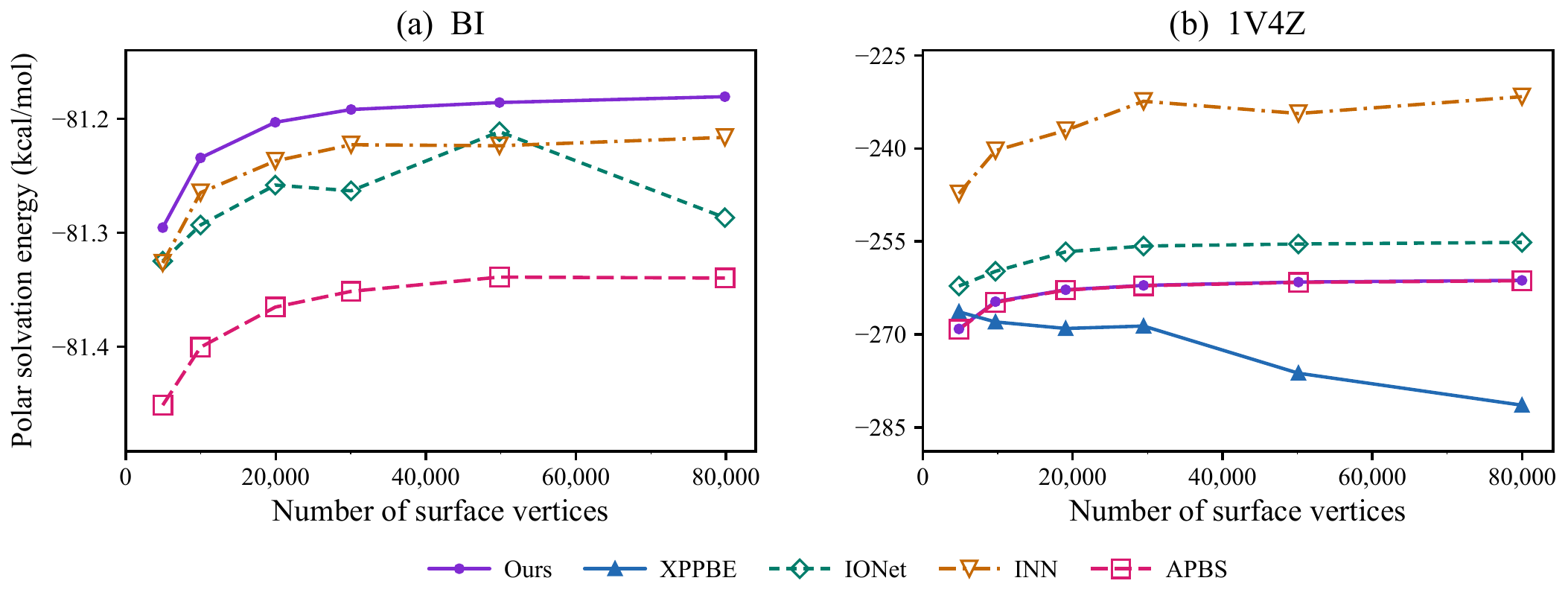}
}
\caption{Polar solvation free energy under surface mesh refinement for BI (left) and 1V4Z (right). The purple curves represent AMFSNet. The horizontal dashed line in (a) marks the analytical energy for BI. In (b), the XPPBE curve for BI is omitted because the wider vertical scale needed to display it would obscure the differences among the other curves.}
\label{fig:energy-convergence}
\end{figure}

The effect of surface mesh refinement on the polar solvation free energy is examined for the BI and 1V4Z. For this study, six surface meshes are generated independently by varying the grid resolution in NanoShaper. At each
refinement level, all methods use the same surface geometry and atomic data.
Figure~\ref{fig:energy-convergence} shows the LPB results in row~(a) and the NPB results in row~(b), with BI on the left and 1V4Z on the right.
For the LPB problem, the AMFSNet energy approaches the analytical value for BI monotonically from below, with progressively smaller changes as the mesh is refined (Fig.~\ref{fig:energy-convergence}\subref{fig:convergence-lpb},~left). For 1V4Z, the AMFSNet and AFMPB curves rise steeply over the first few refinement levels and then gradually flatten (Fig.~\ref{fig:energy-convergence}\subref{fig:convergence-lpb},~right). The gap between the two curves narrows on the finer meshes. XPPBE follows a similar trend with slight fluctuations, whereas IONet and INN
yield appreciably less negative energies.

For the NPB problem, the APBS reference energy is recomputed for each surface mesh on a fixed Cartesian grid of $513^3$ nodes. For BI, the AMFSNet and APBS curves are nearly parallel and both level off as the mesh is refined
(Fig.~\ref{fig:energy-convergence}\subref{fig:convergence-npb},~left). The narrow vertical scale accentuates the small, nearly constant offset between the two curves. For 1V4Z, AMFSNet shows the closest agreement with APBS among the four neural network methods (Fig.~\ref{fig:energy-convergence}\subref{fig:convergence-npb},~right). The two curves nearly coincide from the coarsest to the finest mesh. The IONet and INN curves remain above the APBS reference, while the XPPBE curve deviates further from it on the finer meshes.

\section{Conclusions and future work}
\label{sec:conclusions}

This paper has introduced AMFSNet, an adaptive dual-branch radial basis function network for three-dimensional PB interface problems. After the Coulomb singularities are separated analytically, the Laplace and Yukawa kernels satisfy the regularized LPB equations by construction, leaving only the interface and outer boundary conditions to be fitted. For NPB problems, convolving Gaussian sources with the Yukawa kernel yields particular solutions that allow the solvent residual to be evaluated analytically. In both models, basis functions are added where residuals are large, and their centers and coefficients are jointly optimized.
Among the four networks, AMFSNet achieved the lowest relative error in the interface reaction potential for every LPB and NPB test case. It also used the fewest parameters. Across the ten NPB cases, the largest relative error in polar solvation free energy for AMFSNet was $0.302\%$.
AMFSNet had the shortest mean optimization time for both models, although IONet was faster on 1RMP, the largest molecule tested. Future work will explore alternative bases for the particular solution and focus on improving the efficiency and scalability of nonlinear optimization for large biomolecular systems.

\bibliographystyle{elsarticle-num}
\bibliography{references}

@article{mathon1977approximate,
  title={The Approximate Solution of Elliptic Boundary-Value Problems by Fundamental Solutions},
  author={Mathon, Rudolf and Johnston, R. L.},
  journal={SIAM Journal on Numerical Analysis},
  volume={14},
  number={4},
  pages={638--650},
  year={1977},
  doi={10.1137/0714043}
}

@article{geng2017twocomponent,
  author  = {Geng, Weihua and Zhao, Shan},
  title   = {A two-component {Matched Interface and Boundary} ({MIB}) regularization for charge singularity in implicit solvation},
  journal = {Journal of Computational Physics},
  volume  = {351},
  pages   = {25--39},
  year    = {2017},
  doi     = {10.1016/j.jcp.2017.09.026}
}

@article{fairweather1998elliptic,
  title={The method of fundamental solutions for elliptic boundary value problems},
  author={Fairweather, Graeme and Karageorghis, Andreas},
  journal={Advances in Computational Mathematics},
  volume={9},
  number={1-2},
  pages={69--95},
  year={1998},
  doi={10.1023/a:1018981221740}
}

@article{alves2005nonhomogeneous,
  title={A new method of fundamental solutions applied to nonhomogeneous elliptic problems},
  author={Alves, C. J. S. and Chen, C. S.},
  journal={Advances in Computational Mathematics},
  volume={23},
  number={1-2},
  pages={125--142},
  year={2005},
  doi={10.1007/s10444-004-1833-5}
}

@article{barnett2008stability,
  title={Stability and convergence of the method of fundamental solutions for {Helmholtz} problems on analytic domains},
  author={Barnett, A. H. and Betcke, T.},
  journal={Journal of Computational Physics},
  volume={227},
  number={14},
  pages={7003--7026},
  year={2008},
  doi={10.1016/j.jcp.2008.04.008}
}

@article{shigeta2012adaptive,
  title={Adaptive multilayer method of fundamental solutions using a weighted greedy {QR} decomposition for the {Laplace} equation},
  author={Shigeta, Takemi and Young, D. L. and Liu, Chein-Shan},
  journal={Journal of Computational Physics},
  volume={231},
  number={21},
  pages={7118--7132},
  year={2012},
  doi={10.1016/j.jcp.2012.05.036}
}

@article{wang2012trefftz,
  title={Solving the nonlinear {Poisson}-type problems with {F-Trefftz} hybrid finite element model},
  author={Wang, Hui and Qin, Qing-Hua and Liang, Xing-Pei},
  journal={Engineering Analysis with Boundary Elements},
  volume={36},
  number={1},
  pages={39--46},
  year={2012},
  doi={10.1016/j.enganabound.2011.04.008}
}

@article{ala2015coupled,
  title={The Method of Fundamental Solutions in Solving Coupled Boundary Value Problems for {M/EEG}},
  author={Ala, G. and Fasshauer, G. and Francomano, E. and Ganci, S. and McCourt, M.},
  journal={SIAM Journal on Scientific Computing},
  volume={37},
  number={4},
  pages={B570--B590},
  year={2015},
  doi={10.1137/13094921x}
}

@article{oh2019adaptive,
  title={An adaptive method of fundamental solutions for solving the {Laplace} equation},
  author={Oh, Jaeyoun and Zhu, Huiqing and Fu, Zhuojia},
  journal={Computers \& Mathematics with Applications},
  volume={77},
  number={7},
  pages={1828--1840},
  year={2019},
  doi={10.1016/j.camwa.2018.11.021}
}

@article{wang2025adaptivemfs,
  title={An adaptive method of fundamental solutions using physics-informed neural networks},
  author={Wang, Fajie and Li, Xin and Liu, Hanqing and Qiu, Lin and Yue, Xingxing},
  journal={Engineering Analysis with Boundary Elements},
  volume={178},
  pages={106295},
  year={2025},
  doi={10.1016/j.enganabound.2025.106295}
}

@article{kirkwood1934zwitterions,
  title={Theory of Solutions of Molecules Containing Widely Separated Charges with Special Application to Zwitterions},
  author={Kirkwood, John G.},
  journal={The Journal of Chemical Physics},
  volume={2},
  number={7},
  pages={351--361},
  year={1934},
  doi={10.1063/1.1749489}
}

@article{juffer1991macromolecule,
  title={The electric potential of a macromolecule in a solvent: A fundamental approach},
  author={Juffer, Andr{\'{e}} H. and Botta, Eugen F. F. and van Keulen, Bert A. M. and van der Ploeg, Auke and
    Berendsen, Herman J. C.},
  journal={Journal of Computational Physics},
  volume={97},
  number={1},
  pages={144--171},
  year={1991},
  doi={10.1016/0021-9991(91)90043-k}
}

@article{baker2001electrostatics,
  title={Electrostatics of nanosystems: Application to microtubules and the ribosome},
  author={Baker, Nathan A. and Sept, David and Joseph, Simpson and Holst, Michael J. and McCammon, J. Andrew},
  journal={Proceedings of the National Academy of Sciences},
  volume={98},
  number={18},
  pages={10037--10041},
  year={2001},
  doi={10.1073/pnas.181342398}
}

@article{boschitsch2004hybrid,
  title={Hybrid boundary element and finite difference method for solving the nonlinear {Poisson--Boltzmann} equation},
  author={Boschitsch, Alexander H. and Fenley, Marcia O.},
  journal={Journal of Computational Chemistry},
  volume={25},
  number={7},
  pages={935--955},
  year={2004},
  doi={10.1002/jcc.20000}
}

@article{chen2007finiteelement,
  title={The Finite Element Approximation of the Nonlinear {Poisson--Boltzmann} Equation},
  author={Chen, Long and Holst, Michael J. and Xu, Jinchao},
  journal={SIAM Journal on Numerical Analysis},
  volume={45},
  number={6},
  pages={2298--2320},
  year={2007},
  doi={10.1137/060675514}
}

@article{geng2007singularities,
  title={Treatment of charge singularities in implicit solvent models},
  author={Geng, Weihua and Yu, Sining and Wei, Guowei},
  journal={The Journal of Chemical Physics},
  volume={127},
  number={11},
  pages={114106},
  year={2007},
  doi={10.1063/1.2768064}
}

@article{lu2008review,
  title={Recent Progress in Numerical Methods for the {Poisson-Boltzmann} Equation in Biophysical Applications},
  author={Lu, B. Z. and Zhou, Y. C. and Holst, M. J. and McCammon, J. A.},
  journal={Communications in Computational Physics},
  volume={3},
  number={5},
  pages={973--1009},
  year={2008},
  doi={10.4208/cicp.2008.v3.p973}
}

@article{lu2010afmpb,
  title={{AFMPB}: An adaptive fast multipole {Poisson--Boltzmann} solver for calculating electrostatics in biomolecular systems},
  author={Lu, Benzhuo and Cheng, Xiaolin and Huang, Jingfang and McCammon, J. Andrew},
  journal={Computer Physics Communications},
  volume={181},
  number={6},
  pages={1150--1160},
  year={2010},
  doi={10.1016/j.cpc.2010.02.015}
}

@article{jurrus2018apbs,
  title={Improvements to the {APBS} biomolecular solvation software suite},
  author={Jurrus, Elizabeth and Engel, Dave and Star, Keith and Monson, Kyle and Brandi, Juan and Felberg, Lisa E. and
    Brookes, David H. and Wilson, Leighton and Chen, Jiahui and Liles, Karina and Chun, Minju and Li, Peter
    and Gohara, David W. and Dolinsky, Todd and Konecny, Robert and Koes, David R. and Nielsen, Jens Erik and
    Head-Gordon, Teresa and Geng, Weihua and Krasny, Robert and Wei, Guo-Wei and Holst, Michael J. and
    McCammon, J. Andrew and Baker, Nathan A.},
  journal={Protein Science},
  volume={27},
  number={1},
  pages={112--128},
  year={2018},
  doi={10.1002/pro.3280}
}

@article{zhou2023kernelfree,
  title={A kernel-free boundary integral method for the nonlinear {Poisson-Boltzmann} equation},
  author={Zhou, Han and Yang, Jiahe and Ying, Wenjun},
  journal={Journal of Computational Physics},
  volume={493},
  pages={112423},
  year={2023},
  doi={10.1016/j.jcp.2023.112423}
}

@article{liu2024unfitted,
  title={An Unfitted Finite Element {Poisson--Boltzmann} Solver with Automatic Resolving of Curved Molecular Surface},
  author={Liu, Ziyang and Gui, Sheng and Lu, Benzhuo and Zhang, Linbo},
  journal={The Journal of Physical Chemistry B},
  volume={128},
  number={27},
  pages={6463--6475},
  year={2024},
  doi={10.1021/acs.jpcb.4c01894}
}

@article{zhao2024nonlinearenergy,
  title={Calculation of electrostatic free energy for the nonlinear {Poisson-Boltzmann} model based on the dimensionless potential},
  author={Zhao, Shan and Ijaodoro, Idowu E. and McGowan, Mark and Alexov, Emil},
  journal={Journal of Computational Physics},
  volume={497},
  pages={112634},
  year={2024},
  doi={10.1016/j.jcp.2023.112634}
}

@article{wu2022inn,
  title={{INN}: Interfaced neural networks as an accessible meshless approach for solving interface {PDE} problems},
  author={Wu, Sidi and Lu, Benzhuo},
  journal={Journal of Computational Physics},
  volume={470},
  pages={111588},
  year={2022},
  doi={10.1016/j.jcp.2022.111588}
}

@article{wu2024ionet,
  title={Solving parametric elliptic interface problems via interfaced operator network},
  author={Wu, Sidi and Zhu, Aiqing and Tang, Yifa and Lu, Benzhuo},
  journal={Journal of Computational Physics},
  volume={514},
  pages={113217},
  year={2024},
  doi={10.1016/j.jcp.2024.113217}
}

@article{achondo2025xppbe,
  title={An Investigation of Physics Informed Neural Networks to Solve the {Poisson--Boltzmann} Equation in Molecular Electrostatics},
  author={Achondo, Mart{\'{\i}}n A. and Chaudhry, Jehanzeb H. and Cooper, Christopher D.},
  journal={Journal of Chemical Theory and Computation},
  volume={21},
  number={7},
  pages={3726--3744},
  year={2025},
  doi={10.1021/acs.jctc.4c01747}
}

@article{park2025nonlinearpinn,
  title={A physics-informed neural network based method for the nonlinear {Poisson-Boltzmann} equation and its error analysis},
  author={Park, Hyeokjoo and Jo, Gwanghyun},
  journal={Journal of Computational Physics},
  volume={522},
  pages={113579},
  year={2025},
  doi={10.1016/j.jcp.2024.113579}
}

@article{sanner1996reduced,
  title={Reduced surface: An efficient way to compute molecular surfaces},
  author={Sanner, Michel F. and Olson, Arthur J. and Spehner, Jean-Claude},
  journal={Biopolymers},
  volume={38},
  number={3},
  pages={305--320},
  year={1996},
  doi={10.1002/(sici)1097-0282(199603)38:3<305::aid-bip4>3.0.co;2-y}
}

@article{decherchi2013nanoshaper,
  title={A general and Robust Ray-Casting-Based Algorithm for Triangulating Surfaces at the Nanoscale},
  author={Decherchi, Sergio and Rocchia, Walter},
  journal={PLoS ONE},
  volume={8},
  number={4},
  pages={e59744},
  year={2013},
  doi={10.1371/journal.pone.0059744}
}

@article{tibshirani1996regression,
  title={Regression Shrinkage and Selection Via the Lasso},
  author={Tibshirani, Robert},
  journal={Journal of the Royal Statistical Society Series B: Statistical Methodology},
  volume={58},
  number={1},
  pages={267--288},
  year={1996},
  doi={10.1111/j.2517-6161.1996.tb02080.x}
}

@inproceedings{kingma2014adam,
  title={{Adam}: A Method for Stochastic Optimization},
  author={Kingma, Diederik P. and Ba, Jimmy},
  booktitle={Proceedings of the 3rd International Conference on Learning Representations ({ICLR})},
  year={2015},
  url={https://arxiv.org/abs/1412.6980}
}

@article{grassmann2023complementarity,
  author = {Grassmann, Greta and Di Rienzo, Lorenzo and Gosti, Giorgio and Leonetti, Marco and Ruocco, Giancarlo and Miotto, Mattia and Milanetti, Edoardo},
  title = {Electrostatic complementarity at the interface drives transient protein-protein interactions},
  journal = {Scientific Reports},
  year = {2023},
  volume = {13},
  pages = {10207},
  doi = {10.1038/s41598-023-37130-z}
}

@article{chen2011mibpb,
  author = {Chen, Duan and Chen, Zhan and Chen, Changjun and Geng, Weihua and Wei, Guo-Wei},
  title = {{MIBPB}: A software package for electrostatic analysis},
  journal = {Journal of Computational Chemistry},
  year = {2011},
  volume = {32},
  number = {4},
  pages = {756--770},
  doi = {10.1002/jcc.21646}
}

@article{fogolari1999linearized,
  author = {Fogolari, Federico and Zuccato, Pierfrancesco and Esposito, Gennaro and Viglino, Paolo},
  title = {Biomolecular electrostatics with the linearized {Poisson--Boltzmann} equation},
  journal = {Biophysical Journal},
  year = {1999},
  volume = {76},
  number = {1},
  pages = {1--16},
  doi = {10.1016/S0006-3495(99)77173-0}
}

@article{liu2020mscalednn,
  author = {Liu, Ziqi and Cai, Wei and Xu, Zhi-Qin John},
  title = {Multi-Scale Deep Neural Network ({MscaleDNN}) for Solving {Poisson--Boltzmann} Equation in Complex Domains},
  journal = {Communications in Computational Physics},
  year = {2020},
  volume = {28},
  number = {5},
  pages = {1970--2001},
  doi = {10.4208/cicp.OA-2020-0179}
}

@article{huang2026neuralpb,
  author = {Huang, Zunding and Li, Bo and Wang, Zhongming and Zhang, Zhiwen},
  title = {Neural network {Poisson--Boltzmann} electrostatics for biomolecular interactions},
  journal = {Journal of Computational Physics},
  year = {2026},
  volume = {544},
  pages = {114446},
  doi = {10.1016/j.jcp.2025.114446}
}

@article{raissi2019physics,
  author = {Raissi, Maziar and Perdikaris, Paris and Karniadakis, George E.},
  title = {Physics-informed neural networks: A deep learning framework for solving forward and inverse problems involving nonlinear partial differential equations},
  journal = {Journal of Computational Physics},
  year = {2019},
  volume = {378},
  pages = {686--707},
  doi = {10.1016/j.jcp.2018.10.045}
}

@article{hu2022dcsnn,
  author = {Hu, Wei-Fan and Lin, Te-Sheng and Lai, Ming-Chih},
  title = {A discontinuity capturing shallow neural network for elliptic interface problems},
  journal = {Journal of Computational Physics},
  year = {2022},
  volume = {469},
  pages = {111576},
  doi = {10.1016/j.jcp.2022.111576}
}

@article{tseng2023cusp,
  author = {Tseng, Yu-Hau and Lin, Te-Sheng and Hu, Wei-Fan and Lai, Ming-Chih},
  title = {A cusp-capturing {PINN} for elliptic interface problems},
  journal = {Journal of Computational Physics},
  year = {2023},
  volume = {491},
  pages = {112359},
  doi = {10.1016/j.jcp.2023.112359}
}

@article{kweyu2020fast,
  author  = {Kweyu, Cleophas and Feng, Lihong and
             Stein, Matthias and Benner, Peter},
  title   = {Fast solution of the linearized
             {Poisson--Boltzmann} equation with nonaffine
             parametrized boundary conditions using
             the reduced basis method},
  journal = {Computing and Visualization in Science},
  volume  = {23},
  pages   = {15},
  year    = {2020},
  doi     = {10.1007/s00791-020-00336-z}
}

@article{chen2011tmsmesh,
  title   = {{TMSmesh}: A Robust Method for Molecular Surface Mesh Generation Using a Trace Technique},
  author  = {Chen, Minxin and Lu, Benzhuo},
  journal = {Journal of Chemical Theory and Computation},
  volume  = {7},
  number  = {1},
  pages   = {203--212},
  year    = {2011},
  doi     = {10.1021/ct100376g}
}

@article{harris2017numerical,
  title   = {Numerical Difficulties Computing Electrostatic Potentials Near Interfaces with the
             {Poisson--Boltzmann} Equation},
  author  = {Harris, Robert C. and Boschitsch, Alexander H.
             and Fenley, M{\'a}rcia O.},
  journal = {Journal of Chemical Theory and Computation},
  volume  = {13},
  number  = {8},
  pages   = {3945--3951},
  year    = {2017},
  doi     = {10.1021/acs.jctc.7b00487}
}

@article{levenberg1944method,
  title   = {A method for the solution of certain non-linear problems in least squares},
  author  = {Levenberg, Kenneth},
  journal = {Quarterly of Applied Mathematics},
  volume  = {2},
  number  = {2},
  pages   = {164--168},
  year    = {1944},
  doi     = {10.1090/qam/10666}
}

@article{marquardt1963algorithm,
  title   = {An algorithm for least-squares estimation of nonlinear parameters},
  author  = {Marquardt, Donald W.},
  journal = {Journal of the Society for Industrial and
             Applied Mathematics},
  volume  = {11},
  number  = {2},
  pages   = {431--441},
  year    = {1963},
  doi     = {10.1137/0111030}
}

@article{lee2021regularization,
  author  = {Lee, Arum and Geng, Weihua and Zhao, Shan},
  title   = {Regularization methods for the {Poisson--Boltzmann} equation: Comparison and accuracy recovery},
  journal = {Journal of Computational Physics},
  volume  = {426},
  pages   = {109958},
  year    = {2021},
  doi     = {10.1016/j.jcp.2020.109958}
}

@article{chen1991orthogonal,
  author  = {Chen, S. and Cowan, C. F. N. and Grant, P. M.},
  title   = {Orthogonal least squares learning algorithm for radial basis function networks},
  journal = {IEEE Transactions on Neural Networks},
  year    = {1991},
  volume  = {2},
  number  = {2},
  pages   = {302--309},
  doi     = {10.1109/72.80341}
}




\end{document}